\documentclass[11pt]{article}
\usepackage[T1]{fontenc}
\usepackage[utf8]{inputenc}
\usepackage[a4paper,hmargin=26mm,vmargin=25mm]{geometry}
\usepackage{amsmath,amssymb,amsthm,mathtools}
\IfFileExists{newtxtext.sty}{\usepackage{newtxtext,newtxmath}}{\usepackage{txfonts}}
\usepackage{aliascnt}
\usepackage{authblk,microtype,enumitem,needspace}
\usepackage{xcolor}
\usepackage[most]{tcolorbox}
\usepackage{tikz}
\usetikzlibrary{positioning,arrows.meta,calc}
\usepackage{float}
\usepackage[font=small,labelfont=bf,labelsep=period]{caption}
\usepackage{titlesec}
\usepackage{placeins}

\allowdisplaybreaks[1]

\definecolor{cmpsectionrule}{HTML}{DFD7E5}
\titleformat{\section}[hang]
  {\normalfont\large\bfseries}{\thesection.}{0.72em}{}
  [\vspace{2pt}\color{cmpsectionrule}\titlerule]
\titleformat{\subsection}[hang]
  {\normalfont\normalsize\bfseries}{\thesubsection.}{0.68em}{}
\titlespacing*{\section}{0pt}{4.0ex plus 1.0ex minus .3ex}{1.9ex plus .3ex}
\titlespacing*{\subsection}{0pt}{3.0ex plus .6ex minus .2ex}{1.25ex plus .2ex}
\setlist[itemize]{topsep=4pt,itemsep=1.5pt,parsep=0pt}
\setlist[enumerate]{topsep=4pt,itemsep=1.5pt,parsep=0pt}

\definecolor{cmpthmframe}{HTML}{563A6E}    
\definecolor{cmpthmback}{HTML}{F2EEF6}     
\definecolor{cmppropframe}{HTML}{293F73}   
\definecolor{cmppropback}{HTML}{EDF1F9}    
\definecolor{cmplemmaframe}{HTML}{4C7185}  
\definecolor{cmplemmaback}{HTML}{EEF4F7}
\definecolor{cmpcorframe}{HTML}{347367}    
\definecolor{cmpcorback}{HTML}{ECF5F1}
\definecolor{cmpdefframe}{HTML}{3D7468}    
\definecolor{cmpdefback}{HTML}{EEF7F3}
\definecolor{cmpassframe}{HTML}{776386}    
\definecolor{cmpassback}{HTML}{F3F0F7}
\definecolor{cmpremarkframe}{HTML}{936D3D} 
\definecolor{cmpremarkback}{HTML}{FCF5E9}
\definecolor{cmpneutralframe}{HTML}{60758A}
\definecolor{cmpneutralback}{HTML}{EFF4F8}

\colorlet{paperpurple}{cmpthmframe}
\colorlet{paperpurpleframe}{cmpthmframe}
\colorlet{paperpurplefill}{cmpthmback}
\colorlet{papertheoremfill}{cmpthmback}
\colorlet{paperblue}{cmppropframe}
\colorlet{paperblueframe}{cmppropframe}
\colorlet{paperbluefill}{cmppropback}
\colorlet{paperbluealt}{cmplemmaframe}
\colorlet{paperbluealtframe}{cmplemmaframe}
\colorlet{paperbluealtfill}{cmplemmaback}
\colorlet{paperslate}{cmpcorframe}
\colorlet{paperslateframe}{cmpcorframe}
\colorlet{paperslatefill}{cmpcorback}
\colorlet{papergray}{cmpneutralframe}
\colorlet{papergrayframe}{cmpneutralframe}
\colorlet{papergrayfill}{cmpneutralback}
\colorlet{paperteal}{cmpcorframe}
\colorlet{papertealframe}{cmpcorframe}
\colorlet{papertealfill}{cmpcorback}
\colorlet{papersage}{cmpdefframe}
\colorlet{paperborder}{cmpneutralframe}
\colorlet{paperremarkframe}{cmpremarkframe}
\colorlet{paperremarkfill}{cmpremarkback}
\definecolor{paperlink}{HTML}{0000BB}
\definecolor{papercite}{HTML}{0000BB}
\definecolor{paperurl}{HTML}{0000BB}

\usepackage[hypertexnames=false,colorlinks=true,
  linkcolor=paperlink,citecolor=papercite,urlcolor=paperurl]{hyperref}
\DeclareUrlCommand\path{\urlstyle{rm}}
\usepackage[capitalise,noabbrev,nameinlink]{cleveref}
\crefname{boxtheorem}{Theorem}{Theorems}
\Crefname{boxtheorem}{Theorem}{Theorems}
\crefname{boxproposition}{Proposition}{Propositions}
\Crefname{boxproposition}{Proposition}{Propositions}
\crefname{boxcorollary}{Corollary}{Corollaries}
\Crefname{boxcorollary}{Corollary}{Corollaries}
\crefname{boxlemma}{Lemma}{Lemmas}
\Crefname{boxlemma}{Lemma}{Lemmas}
\crefname{boxdefinition}{Definition}{Definitions}
\Crefname{boxdefinition}{Definition}{Definitions}
\crefname{boxassumption}{Assumption}{Assumptions}
\Crefname{boxassumption}{Assumption}{Assumptions}
\crefname{boxremark}{Remark}{Remarks}
\Crefname{boxremark}{Remark}{Remarks}

\newtheoremstyle{cmpthmstyle}
  {12pt plus 2pt minus 1pt}{9pt plus 2pt minus 1pt}
  {\itshape}{}{\bfseries}{.}{.6em}{}
\newtheoremstyle{cmpdefstyle}
  {10pt plus 2pt minus 1pt}{8pt plus 2pt minus 1pt}
  {\normalfont}{}{\bfseries}{.}{.6em}{}

\theoremstyle{cmpthmstyle}
\newtheorem{boxtheorem}{Theorem}[section]
\newaliascnt{boxproposition}{boxtheorem}
\newtheorem{boxproposition}[boxproposition]{Proposition}
\aliascntresetthe{boxproposition}
\newaliascnt{boxcorollary}{boxtheorem}
\newtheorem{boxcorollary}[boxcorollary]{Corollary}
\aliascntresetthe{boxcorollary}
\newaliascnt{boxlemma}{boxtheorem}
\newtheorem{boxlemma}[boxlemma]{Lemma}
\aliascntresetthe{boxlemma}

\theoremstyle{cmpdefstyle}
\newaliascnt{boxdefinition}{boxtheorem}

\aliascntresetthe{boxdefinition}
\newaliascnt{boxassumption}{boxtheorem}

\aliascntresetthe{boxassumption}
\newaliascnt{boxremark}{boxtheorem}

\aliascntresetthe{boxremark}
\theoremstyle{plain}

\newif\ifcmpdraftboxes
\cmpdraftboxestrue
\tcbset{
  cmpbase/.style={
    enhanced jigsaw,
    arc=1.15mm,outer arc=1.15mm,
    boxsep=2pt,left=3.05mm,right=3.05mm,
    top=2.05mm,bottom=2.05mm,
    before skip=11pt plus 2pt minus 2pt,
    after skip=11pt plus 2pt minus 2pt,
    opacityback=1,opacityframe=1,
    coltext=black,
    parbox=true,breakable
  },
  cmpthm/.style={
    cmpbase,colframe=cmpthmframe,colback=cmpthmback,
    boxrule=1.0pt,leftrule=3.5pt
  },
  cmpprop/.style={
    cmpbase,colframe=cmppropframe,colback=cmppropback,
    boxrule=0.88pt,leftrule=3.1pt
  },
  cmplemma/.style={
    cmpbase,colframe=cmplemmaframe,colback=cmplemmaback,
    boxrule=0.77pt,leftrule=2.6pt
  },
  cmpcor/.style={
    cmpbase,colframe=cmpcorframe,colback=cmpcorback,
    boxrule=0.8pt,leftrule=2.7pt
  },
  cmpdefinition/.style={
    cmpbase,colframe=cmpdefframe,colback=cmpdefback,
    boxrule=0.8pt,leftrule=2.7pt
  },
  cmpassumption/.style={
    cmpbase,colframe=cmpassframe,colback=cmpassback,
    boxrule=0.75pt,leftrule=2.5pt
  },
  cmpremark/.style={
    cmpbase,colframe=cmpremarkframe,colback=cmpremarkback,
    boxrule=0.75pt,leftrule=2.4pt
  }
}
\ifcmpdraftboxes
  \tcolorboxenvironment{boxtheorem}{cmpthm}
  \tcolorboxenvironment{boxproposition}{cmpprop}
  \tcolorboxenvironment{boxlemma}{cmplemma}
  \tcolorboxenvironment{boxcorollary}{cmpcor}
  \tcolorboxenvironment{boxdefinition}{cmpdefinition}
  \tcolorboxenvironment{boxassumption}{cmpassumption}
  \tcolorboxenvironment{boxremark}{cmpremark}
\fi

\newcommand{\N}{\mathcal N}\newcommand{\M}{\mathcal M}
\newcommand{\U}{\mathcal U}
\newcommand{\K}{\mathcal K}\newcommand{\cD}{\mathcal D}
\newcommand{\op}{\mathrm{op}}\newcommand{\F}{\mathrm{F}}
\newcommand{\id}{\mathrm{id}}\newcommand{\Tr}{\operatorname{Tr}}
\newcommand{\one}{\mathbf 1}\newcommand{\ket}[1]{|#1\rangle}
\newcommand{\bra}[1]{\langle#1|}\newcommand{\wh}{\widehat S}
\newcommand{\E}{\mathbb E}
\DeclareMathOperator{\diag}{diag}
\newcommand{\R}{\mathcal R}

\usepackage{booktabs}
\hypersetup{pdftitle={Classical capacity of low-noise quantum channels},pdfauthor={Munan Zhang and Kun Fang},
  pdfsubject={Strong additivity and second-order classical capacity near reversible channels}}
\crefname{appendix}{Appendix}{Appendices}
\Crefname{appendix}{Appendix}{Appendices}
\newcommand{\rec}{\varepsilon_{\mathrm{rec}}}
\newcommand{\Rc}{r_{\mathrm{cl}}^*(d)}
\newcommand{\Rs}{r_{\mathrm{str}}^*(d)}
\newcommand{\Rtwo}{r_2^*(d)}
\newcommand{\Rq}{r_{\mathrm{q}}^*(d)}
\newcommand{\Rr}{r_{\mathrm{roof}}^*(d)}
\newcommand{\rcl}{r_{\mathrm{cl}}(d)}
\newcommand{\rstr}{r_{\mathrm{str}}(d)}
\newcommand{\Qone}{Q^{(1)}}
\newcommand{\pdim}{p_d}

\newcommand{\eD}{\delta_{\mathrm{c}}}

\newcommand{\LL}{\mathcal L}
\newcommand{\arxiv}[1]{\href{https://arxiv.org/abs/#1}{arXiv:#1}}
\newcommand{\doi}[2]{\href{https://doi.org/#1}{#2}}

\title{\bfseries Classical capacity of low-noise quantum channels}
\author{Munan Zhang\enspace and\enspace Kun Fang\thanks{\href{mailto:kunfang@cuhk.edu.cn}{kunfang@cuhk.edu.cn}}}
\affil{School of Data Science, The Chinese University of Hong Kong, Shenzhen,\\
 Guangdong 518172, China}
\date{\vspace{-.9em}17 December 2026}
\begin{document}
\maketitle
\vspace{-.75em}
\begin{abstract}
The classical capacity of a quantum channel is the highest rate at
which classical information can be transmitted with vanishing error
probability. The Holevo--Schumacher--Westmoreland theorem expresses
this capacity as the regularized Holevo information. We prove that
regularization is unnecessary for all sufficiently low-noise channels,
where the noise level is quantified by the optimal recovery error.
We show that the largest noise threshold guaranteeing the single-letter
formula for every channel of input dimension $d$
is $2^{-\Theta(d)}$. This contrasts sharply with a recent result on
quantum capacity, for which the corresponding threshold is $\Omega(1/d)$.
\end{abstract}

\begingroup
\hypersetup{linktoc=all,linkcolor=paperlink}
\linespread{0.96}\small
\setcounter{tocdepth}{1}
\tableofcontents
\endgroup

\clearpage
\section{Introduction and main results}\label{sec:intro}
The classical capacity $C(\N)$ of a quantum channel $\N:A\to B$ is
the supremum of the rates, in bits per channel use, at which classical
messages can be transmitted with vanishing error probability and
without assistance. The Holevo--Schumacher--Westmoreland (HSW)
theorem \cite{sw,hol} expresses this capacity in terms of the
Holevo information
\begin{equation}\label{eq:chi}
 \chi(\N)=\max_{\{q_x,\rho_x\}}
 \left\{S\left(\sum_x q_x\N(\rho_x)\right)
                 -\sum_x q_x S(\N(\rho_x))\right\},
\end{equation}
where $S(\rho)=-\Tr\rho\log_2\rho$. Specifically, the HSW theorem gives
\begin{equation}\label{eq:cap}
 C(\N)=\sup_{n\ge1}\frac{1}{n}\chi(\N^{\otimes n}).
\end{equation}
Product codewords achieve $\chi(\N)$, whereas the optimization in
\eqref{eq:cap} allows entanglement across all $n$ inputs. Hastings
showed that this distinction matters in general \cite{hastings}.
Strong additivity of the Holevo information is known for
entanglement-breaking channels \cite{shorEB}, phase-covariant
channels (covariant under all diagonal unitaries) \cite{wuPhase,sf},
and channels with a qubit output or a qubit environment
\cite{af,goel}. Approximation by channels with additive Holevo
information gives bounds on the regularization gap
$C(\N)-\chi(\N)$ \cite{lkdw}.

For a reversible channel, an orthonormal basis already transmits
$\log_2 d$ bits per use, where $d=\dim A$. The gap therefore vanishes
at zero noise. Does it remain exactly zero for every sufficiently
small perturbation? We prove that it does, and that the largest
recovery radius guaranteeing $C(\N)=\chi(\N)$ for all channels of
input dimension $d$ is $2^{-\Theta(d)}$. By contrast, for quantum
capacity a radius proportional to $1/d$ suffices \cite{mf}.

All systems are finite dimensional. We use base-two logarithms for
information quantities and $\ln$ for natural logarithms.

\subsection{Classical capacity and strong additivity}
We measure the noise by the optimal recovery error \cite{mf}
\begin{equation}\label{eq:recovery}
 \rec(\N)=\min_{\R:B\to A}\frac12
             \|\R\circ\N-\id_A\|_\diamond ,
 \qquad d=\dim A .
\end{equation}
Our first theorem shows that sufficiently accurate recovery guarantees
both a single-letter capacity formula and additivity with every
partner channel.

\begin{boxtheorem}[Classical capacity and strong additivity at low noise]\label{main}
Fix an input dimension $d\ge2$.
\begin{subequations}
\begin{enumerate}[label=\textup{(\roman*)},leftmargin=1.9em,topsep=4pt,itemsep=1pt]
\item \textup{\textbf{Classical capacity.}} There exists $\rcl>0$ such that
every channel $\N$ with input dimension $d$ and $\rec(\N)\le\rcl$ satisfies,
for every $n\ge1$,
\begin{equation}\label{eq:self}
 C(\N)=\frac1n\chi(\N^{\otimes n})=\chi(\N).
\end{equation}
\item \textup{\textbf{Strong additivity.}} There exists $\rstr>0$ such that
every channel $\N$ with input dimension $d$ and $\rec(\N)\le\rstr$ satisfies,
for every channel $\M$,
\begin{equation}\label{eq:exact}
 \chi(\N\otimes\M)=\chi(\N)+\chi(\M).
\end{equation}
\end{enumerate}
\end{subequations}
\end{boxtheorem}

For a fixed $\N$, \eqref{eq:exact} implies \eqref{eq:self} by taking
$\M=\N^{\otimes(n-1)}$ and iterating. The converse would require
control of arbitrary partners, including channels with large recovery error.

\subsection{Second-order classical capacity}
At fixed error, can entangled codewords improve the coefficient of
$\sqrt n$? Let $M^*(\N,n,\varepsilon)$ be the largest number of
equiprobable messages transmissible over $n$ independent uses of
$\N$ with error at most $\varepsilon$, without assistance or feedback.
We allow arbitrary states on $A^{\otimes n}$ and joint decoding.

For an ensemble $\{q_x,\rho_x\}$ attaining \eqref{eq:chi}, write
$\sigma_x=\N(\rho_x)$ and $\bar\sigma=\sum_xq_x\sigma_x$. Let
$V_-(\N)$ and $V_+(\N)$ be the minimum and maximum, respectively, of
\[
 \sum_x q_x V(\sigma_x\Vert\bar\sigma),\qquad
 V(\rho\Vert\sigma)=\Tr\rho\big(\log_2\rho-\log_2\sigma
                         -D(\rho\Vert\sigma)I\big)^2
\]
over all such ensembles, where $D$ denotes quantum relative entropy.
The channel dispersion $V_\varepsilon(\N)$ equals $V_-(\N)$ for
$0<\varepsilon\le1/2$ and $V_+(\N)$ for $1/2<\varepsilon<1$
\cite{tt,sf}. Let $\Phi$ denote the cumulative distribution function
of the standard normal distribution.

\Needspace{10\baselineskip}
\begin{boxtheorem}[Second-order classical capacity at low noise]\label{th:second}
There is a universal $b>0$ such that for every channel $\N$ with
$d=\dim A\ge2$ and $\rec(\N)\le 2^{-bd}$, and every fixed
$0<\varepsilon<1$, under average or maximal error,
\begin{equation}\label{eq:second}
 \log_2 M^*(\N,n,\varepsilon)
 =n\chi(\N)+\sqrt{nV_\varepsilon(\N)}\,\Phi^{-1}(\varepsilon)
   +o(\sqrt n).
\end{equation}
Product codewords attain both terms.
\end{boxtheorem}

The threshold depends only on the input dimension. The expansion
is for each fixed channel and error probability. The coefficient
in \eqref{eq:second} is known for product codewords \cite{tt}.
To prove that it remains optimal for unrestricted encoding, we use
the criterion of Song and Fang \cite[Theorem~1.1]{sf}. It requires
control of nearly optimal ensembles, not just of the optimal value
in \eqref{eq:exact}.

\subsection{How large is each neighborhood?}
Let $\mathcal B_d(r)=\{\N:A\to B\mid\dim A=d,\ \rec(\N)\le r\}$.
For each input dimension $d$, define the optimal radii by
\begin{subequations}
\begin{align}
 \Rc&=\sup\bigl\{r\ge0:C(\N)=\chi(\N)
     \ \text{for every }\N\in\mathcal B_d(r)\bigr\},\label{eq:radius}\\
 \Rs&=\sup\bigl\{r\ge0:\chi(\N\otimes\M)=\chi(\N)+\chi(\M)
     \ \text{for every }\N\in\mathcal B_d(r)\text{ and every channel }\M\bigr\},
     \label{eq:radius-str}\\
 \Rtwo&=\sup\bigl\{r\ge0:\eqref{eq:second}\text{ holds for every }
     \N\in\mathcal B_d(r)\text{ and every fixed }\varepsilon\in(0,1)\bigr\}.
     \label{eq:radius-second}
\end{align}
\end{subequations}

Since $\chi(\N^{\otimes n})\ge n\chi(\N)$, the condition $C(\N)=\chi(\N)$
in \eqref{eq:radius} is equivalent to \eqref{eq:self} for all $n$.
Thus $\Rs\le\Rc$. In \eqref{eq:radius-second} we require both error
criteria. Since any vanishing-error code eventually meets any fixed
positive error tolerance, \eqref{eq:second} implies $C(\N)\le\chi(\N)$.
Hence $\Rtwo\le\Rc$ as well.

\begin{boxtheorem}[Optimal stability radii]\label{cap}
As $d\to\infty$,
\[
 \Rc=2^{-\Theta(d)},\qquad
 \Rs=2^{-\Theta(d)},\qquad
 \Rtwo=2^{-\Theta(d)}.
\]
\end{boxtheorem}

More precisely, with the same $b$ as in \cref{th:second}, for all
sufficiently large $d$ we have
\begin{equation}\label{eq:radii}
 2^{-bd}\le r^*(d)\le\Rc\le 2^{-d/1000}
 \qquad\text{for }r^*(d)\in\{\Rs,\Rtwo\}.
\end{equation}
The lower bound holds for every $d\ge2$. For the upper bound we give
a unital channel on a Lindblad semigroup within $\pdim:=2^{-d/1000}$
of the identity in half diamond norm for which
$\chi(\N^{\otimes2})>2\chi(\N)$. The constant in the exponent is
chosen for simplicity. These bounds do not order $\Rs$ and $\Rtwo$.

\subsection{Comparison with quantum capacity}\label{sec:introcomp}
Let $\N^c$ be a complementary channel of $\N$. The
Lloyd--Shor--Devetak theorem \cite{lloyd,shorQ,dev} gives the
quantum capacity in qubits per channel use:
\[
 \Qone(\N)=\max_\rho\big\{S(\N(\rho))-S(\N^c(\rho))\big\},
 \qquad Q(\N)=\sup_{n\ge1}\frac1n\Qone(\N^{\otimes n}).
\]
The quantum stability radius $\Rq$ is defined by replacing $C=\chi$
in \eqref{eq:radius} with $Q=\Qone$. Mao and Fang
\cite[Theorem~1.1]{mf} proved $\Rq\ge10^{-5}/d$ and obtained the
second-order expansion for quantum communication throughout that ball.
Bhalerao et al.\ \cite[Theorem~2]{bll} proved that
$\eD(\N):=\log_2 d-\Qone(\N)\le1/(12d^2)$ is also sufficient for
$Q(\N)=\Qone(\N)$. The two noise parameters give the same separation.

\begin{table}[H]
\centering\small
\caption{Maximum noise thresholds below which every channel of input
dimension $d$ satisfies the indicated equality. The quantum entries
give lower bounds on these thresholds.}
\label{tab:radii}
\setlength{\tabcolsep}{4pt}\renewcommand{\arraystretch}{1.25}
\begin{tabular*}{\linewidth}{@{\extracolsep{\fill}}lll@{}}
\toprule
Noise parameter & Classical: $C=\chi$ & Quantum: $Q=\Qone$\\
\midrule
Recovery error $\rec$ & $2^{-\Theta(d)}$ \ (\cref{cap}) & $\Omega(1/d)$ \ \cite{mf}\\
Deficit $\eD$ in bits & $2^{-\Theta(d)}$ \ (\cref{cor:deficit}) & $\Omega(1/d^2)$ \ \cite{bll}\\
\bottomrule
\end{tabular*}
\end{table}
In particular, the \emph{same} channels in \cref{th:upper-eps} satisfy
\begin{equation}\label{eq:sep}
 Q(\N)=\Qone(\N)
 \qquad\text{and}\qquad
 C(\N)>\chi(\N).
\end{equation}
Thus entangling the inputs can improve the Holevo information per
use even when the coherent information is additive at every blocklength.

\subsection{Proof outline}
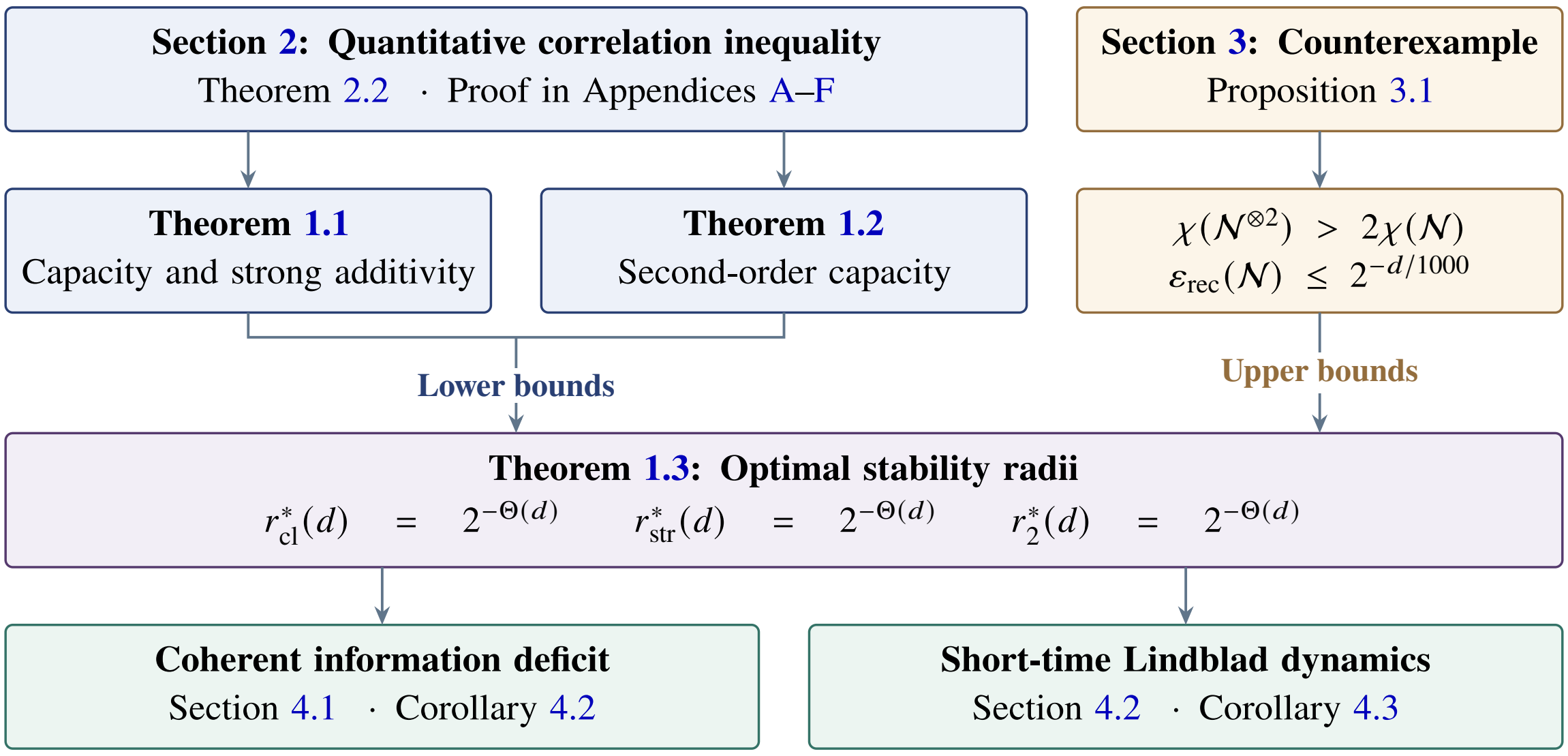
\begin{figure}[H]
\centering
\begin{tikzpicture}[
  every node/.style={font=\small,align=center},
  panel/.style={draw,rounded corners=2pt,line width=.65pt,
    inner xsep=3pt,inner ysep=3pt,outer sep=0pt,minimum height=12mm},
  lower/.style={panel,draw=paperblueframe,fill=paperbluefill},
  upper/.style={panel,draw=paperremarkframe,fill=paperremarkfill},
  result/.style={panel,draw=paperpurpleframe,fill=paperpurplefill},
  app/.style={panel,draw=papertealframe,fill=papertealfill},
  edge/.style={line width=.72pt,draw=papergrayframe},
  flow/.style={edge,-{Stealth[length=1.8mm,width=1.5mm]}},
  tag/.style={font=\footnotesize\bfseries,fill=white,inner sep=1.6pt}]
 \node[lower,text width=97mm] (corr) at (-2.6,0)
   {\textbf{Section~\ref{sec:reduction}: Quantitative correlation inequality}\\[1pt]
    Theorem~\ref{th:compare} \enspace$\cdot$\enspace Proof in Appendices~\ref{sec:entropy}--\ref{sec:closing}};
 \node[upper,text width=45mm] (witness) at (5.2,0)
   {\textbf{Section~\ref{sec:upper}: Counterexample}\\[1pt]
    Proposition~\ref{th:upper-eps}};
 \node[lower,text width=45mm] (first) at (-5.2,-1.76)
   {\textbf{Theorem~\ref{main}}\\[1pt]Capacity and strong additivity};
 \node[lower,text width=45mm] (second) at (0,-1.76)
   {\textbf{Theorem~\ref{th:second}}\\[1pt]Second-order capacity};
 \node[upper,text width=45mm] (example) at (5.2,-1.76)
   {$\chi(\N^{\otimes2})>2\chi(\N)$\\[1pt]$\rec(\N)\le 2^{-d/1000}$};
 \draw[flow] (corr.south -| first.north) -- (first.north);
 \draw[flow] (corr.south -| second.north) -- (second.north);
 \draw[flow] (witness.south) -- (example.north);
 \node[result,text width=149mm,minimum height=13mm] (radii) at (0,-4.18)
   {\textbf{Theorem~\ref{cap}: Optimal stability radii}\\[2pt]
     $\Rc=2^{-\Theta(d)}\qquad \Rs=2^{-\Theta(d)}\qquad \Rtwo=2^{-\Theta(d)}$};
 \draw[edge] (first.south) -- ++(0,-.24) -| (second.south);
 \draw[flow] (-2.6,-2.60) -- node[tag,text=paperblueframe] {Lower bounds} (radii.north -| corr.south);
 \draw[flow] (example.south) -- node[tag,text=paperremarkframe] {Upper bounds} (radii.north -| example.south);
 \node[app,text width=71mm] (deficit) at (-3.9,-5.99)
   {\textbf{Coherent information deficit}\\[1pt]Section~\ref{sec:deficit} \enspace$\cdot$\enspace Corollary~\ref{cor:deficit}};
 \node[app,text width=71mm] (lindblad) at (3.9,-5.99)
   {\textbf{Short-time Lindblad dynamics}\\[1pt]Section~\ref{sec:lindblad} \enspace$\cdot$\enspace Corollary~\ref{cor:lind}};
 \draw[flow] (radii.south -| deficit.north) -- (deficit.north);
 \draw[flow] (radii.south -| lindblad.north) -- (lindblad.north);
\end{tikzpicture}
\caption{Proof of the main results and their applications. A common
correlation estimate gives all three lower bounds. A single channel
with a two-use advantage gives all three upper bounds.}\label{fig:roadmap}
\end{figure}

\Cref{fig:roadmap} shows the two parts of the proof. A bound on the
correlations retained by the environment gives strong additivity.
Its quantitative remainder controls nearly optimal ensembles at
second order. Recent work seeks counterexamples to additivity in
small dimensions \cite{wu,fang}. To bound the radii from above,
we ask how close a counterexample can be to the identity.

\Needspace{7\baselineskip}
\section{A correlation inequality for low-noise channels}\label{sec:reduction}
For a channel $\N$ and input state $\pi$, we use the \emph{convex roof
of the output entropy} and the \emph{$\chi$-function} of $\N$
\cite{shir,shi06}:
\begin{equation}\label{eq:roofdef}
 \wh_\N(\pi)=\min_{\sum_x q_x\psi_x=\pi}\sum_x q_x S(\N(\psi_x)),
 \qquad
 \chi_\N(\pi)=S(\N(\pi))-\wh_\N(\pi).
\end{equation}
The minimum is over pure-state ensembles with average $\pi$.
By concavity of entropy, this convex roof is the convex closure
of $S\circ\N$. Equivalently, for a Stinespring isometry
$V:A\to B\otimes E$ of $\N$,
\[
 \wh_\N(\pi)=E_F(B:E)_{V\pi V^\dagger},
\]
the entanglement of formation of the joint output \cite{msw}.
Indeed, every pure-state decomposition of $V\pi V^\dagger$ lies in
the range of $V$ and pulls back to a decomposition of $\pi$.
In particular, $\wh_\N=\wh_{\N^c}$, since the two reduced states
of a pure bipartite state have the same entropy.

Refining an ensemble into pure states shows that $\chi_\N(\pi)$ is
the maximum Holevo information at fixed average input $\pi$. Thus
$\chi(\N)=\max_\pi\chi_\N(\pi)$ \cite{msw,shor,shir}.

\subsection{An equivalent information inequality}
For a bipartite state $\xi_{AR}$, define the \emph{one-way classical
correlation} from $A$ to $R$ \cite{hv,mista} by
\begin{equation}\label{eq:J}
 J^{\rightarrow}(A:R)_\xi=\sup_{\mathcal P:A\to Z}
     I(Z:R)_{(\mathcal P\otimes\id_R)(\xi)},
\end{equation}
where $\mathcal P$ ranges over measurements on $A$ alone, with
classical output $Z$.

\Needspace{13\baselineskip}
\begin{boxproposition}[Correlation criterion]\label{prop:equiv}
For a channel $\N$ with complement $\N^c:A\to E$ the following are
equivalent.
\begin{enumerate}[label=(\roman*),leftmargin=1.75em]
\item For every channel $\M:A'\to B'$ and every $\rho_{AA'}$,
\begin{equation}\label{roof}
 \wh_{\N\otimes\M}(\rho_{AA'})
 \ge\wh_\N(\rho_A)+\wh_\M(\rho_{A'}).
\end{equation}
\item For every reference system $R$ and every state $\xi_{AR}$,
\begin{equation}\label{goal}
 I(E:R)_{(\N^c\otimes\id_R)(\xi)}
 \le \chi_{\N^c}(\xi_A)+J^{\rightarrow}(A:R)_\xi .
\end{equation}
\end{enumerate}
Either property implies strong additivity of the Holevo information
of $\N$.
\end{boxproposition}

\begin{proof}
Let $\psi_{AA'}$ be pure and let $\M^c:A'\to R$ be complementary to
$\M$. Put $\xi=(\id_A\otimes\M^c)(\psi)$ and
$\omega=(\N^c\otimes\id_R)(\xi)$. The ensemble theorem
\cite{hjw} gives
\begin{equation}\label{eq:steering}
 J^{\rightarrow}(A:R)_\xi=\chi_{\M^c}(\psi_{A'}).
\end{equation}
Indeed, measurements on $A$ realize exactly the ensembles of
$\psi_{A'}$. Their images under $\M^c$ give the conditional states
of $R$, as in the Koashi--Winter identity \cite{kw}.

The joint output of the two Stinespring isometries is pure. Consequently
\begin{align}
 &\wh_{\N\otimes\M}(\psi)-\wh_\N(\psi_A)-\wh_\M(\psi_{A'})\notag\\
 &\quad=S(\omega_{ER})-\wh_{\N^c}(\xi_A)-\wh_{\M^c}(\psi_{A'})
     =\chi_{\N^c}(\xi_A)+J^{\rightarrow}(A:R)_\xi-I(E:R)_\omega .\label{eq:identity}
\end{align}
Conversely, any $\xi_{AR}$ arises this way. Purify $\xi_A$ on $AA'$
with $\dim A'=\operatorname{rank}\xi_A$, and purify $\xi_{AR}$ on
$ARB'$. Uniqueness of purification gives an isometry $A'\to RB'$.
Tracing out $R$ defines $\M$ and tracing out $B'$ gives $\M^c$.
Thus \eqref{goal} is equivalent to \eqref{roof} on pure inputs.
Applying that case to a minimizing ensemble and using convexity of
each marginal closure gives \eqref{roof} for every state.

Finally, subadditivity of the entropy of the average output gives
\[
 \chi_{\N\otimes\M}(\rho_{AA'})
 \le\chi_\N(\rho_A)+\chi_\M(\rho_{A'}).
\]
Maximizing proves one direction of the additivity formula; product
ensembles give the other.
\end{proof}

\subsection{A quantitative correlation inequality}
For a complementary channel $\N^c:A\to E$, define its output diameter by
\[
 \Delta(\N^c)=\sup_{\rho,\sigma}\|\N^c(\rho)-\N^c(\sigma)\|_1 .
\]
For strong additivity it suffices to prove \eqref{goal}. To obtain
the second-order term we keep track of its slack. This slack controls
how much correlation the environment retains with a purification of
the input marginal, even when the reference in \eqref{goal} contains
only part of that purification.

\Needspace{13\baselineskip}
\begin{boxtheorem}[Correlations retained by the environment]\label{th:compare}
Let $\xi_{AR}$ be a state and let $\psi_{AT}$ be any purification of
$\pi=\xi_A$. Write $\omega_{ER}=(\N^c\otimes\id_R)(\xi)$ and
$\tau_{ET}=(\N^c\otimes\id_T)(\psi)$. There are universal constants
$a,\kappa>0$ such that if $r=\operatorname{rank}\pi\ge2$ and
\[
 \Delta\big(\N^c|_{\operatorname{supp}\pi}\big)\le e^{-ar},
\]
then
\begin{equation}\label{eq:strict}
 I(E:R)_\omega+\frac{\kappa}{r}
       \|\tau_{ET}-\tau_E\otimes\tau_T\|_1^2
 \le \chi_{\N^c}(\pi)+J^{\rightarrow}(A:R)_\xi .
\end{equation}
There is no restriction on $\dim R$, $\dim E$ or the nonzero
eigenvalues of $\pi$.
\end{boxtheorem}
The diameter is taken over states supported on $\operatorname{supp}\pi$.
The trace norm is independent of the purification by isometric
invariance. For $r=1$ both sides of \eqref{eq:strict} vanish.
We prove the theorem in \cref{sec:entropy,sec:measurement,sec:rvcost,sec:setup,sec:restore,sec:closing}.
The factor $1/r$ is optimal up to an absolute constant, even for product
states $\xi_{AR}$ and arbitrarily small diameter; see
\cref{sec:sharp-rank}.

\subsection{Classical capacity and strong additivity}
\begin{proof}[Proof of \cref{main}]
Let $a$ be as in \cref{th:compare} and put $b=2a\log_2 e+2$.
We show that the common choice $\rcl=\rstr=2^{-bd}$ is admissible.
Suppose $\rec(\N)\le2^{-bd}$. Take an optimal decoder in
\eqref{eq:recovery} and write
$\varepsilon=\rec(\N)$. For any unit vectors $u,v$, let $P_u,P_v$
denote their projectors. The root fidelity of the environment states is
\begin{align*}
 \big\|\sqrt{\N^c(P_u)}\sqrt{\N^c(P_v)}\big\|_1
 &=\|\N(\ket u\bra v)\|_1\\
 &\ge\|(\R\circ\N)(\ket u\bra v)\|_1\ge1-2\varepsilon .
\end{align*}
The equality follows from Uhlmann's theorem \cite{uhl} applied to
the Stinespring vectors: maximizing their overlap over output
unitaries gives the trace norm by duality. The inequalities use
trace-norm contractivity of a channel (also on non-Hermitian inputs,
by its isometric dilation) and the definition of the diamond norm.
The trace distance of the two states is at most that of the
purifications attaining this overlap. By convexity it suffices to consider pure inputs, so for
$\varepsilon\le1/2$ we obtain
\begin{equation}\label{eq:diam}
 \Delta(\N^c)\le4\sqrt{\varepsilon(1-\varepsilon)}
 \le4\sqrt{\varepsilon}.
\end{equation}
As $4\,2^{-bd/2}\le e^{-ad}$ for $d\ge2$,
\eqref{eq:strict} holds for every input marginal. Dropping the
nonnegative trace norm term gives \eqref{goal}.
\Cref{prop:equiv} gives strong additivity \eqref{eq:exact}, proving (ii).
For $n\ge2$, apply (ii) with $\M=\N^{\otimes(n-1)}$ to obtain
$\chi(\N^{\otimes n})=\chi(\N)+\chi(\N^{\otimes(n-1)})$.
Induction gives $\chi(\N^{\otimes n})=n\chi(\N)$, so \eqref{eq:cap}
proves (i).
\end{proof}

More generally, iterating \eqref{eq:exact} for an arbitrary partner gives
\[
 \chi\big((\N\otimes\M)^{\otimes n}\big)
       =n\chi(\N)+\chi(\M^{\otimes n}),\qquad
 C(\N\otimes\M)=C(\N)+C(\M).
\]
Let $\Rr$ be the supremum of $r$ for which \eqref{roof} holds for every
$\N\in\mathcal B_d(r)$, every partner and every input. The same proof
gives $2^{-bd}\le\Rr\le\Rs$, so \cref{cap} also gives $\Rr=2^{-\Theta(d)}$.

\subsection{Second-order optimality of product codewords}\label{sec:second}
We now use the term that was dropped in proving strong additivity.
It controls the loss of correlations when one half of a nearly
optimal joint ensemble is sent through $\N$.

\begin{proof}[Proof of \cref{th:second}]
Take $b$ as in the proof of \cref{main}. Fix any auxiliary channel
$\M:A'\to B'$ and any input ensemble $\{q_x,\rho^x_{AA'}\}$ with
classical label $X$. Write
\[
 \xi^x_{AB'}=(\id_A\otimes\M)(\rho^x),\qquad
 \omega^x_{BB'}=(\N\otimes\id_{B'})(\xi^x)
\]
and retain the label $X$ in the corresponding states $\xi_{XAB'}$
and $\omega_{XBB'}$. By \cite[Theorem~1.1]{sf}, it suffices to prove
that along every sequence of such channels and ensembles,
\begin{equation}\label{eq:nearoptimal}
 \chi(\N\otimes\M)-I(X:BB')_\omega\longrightarrow0
 \quad\Longrightarrow\quad
 I(A:B'|X)_\xi-I(B:B'|X)_\omega\longrightarrow0 .
\end{equation}
The auxiliary channel may vary with no bound on either dimension.

We may take $\rho^x=\psi^x$ pure. Indeed, purify every signal on
a common additional register, append it to $A'$ and let $\M$ discard
it. This leaves $\xi$ and $\omega$ unchanged. The sets of possible
outputs of $\M$ and $\N\otimes\M$ are also unchanged, and hence so
are their Holevo informations.

Let $E$ and $F$ be the environments of $\N$ and $\M$, respectively.
Use $\omega^x_{BEB'F}$ for the pure joint Stinespring output and set
\[
 t_x=\tfrac12\|\omega^x_{EB'F}
              -\omega^x_E\otimes\omega^x_{B'F}\|_1 .
\]
After the isometry for $\M$, the system $B'F$ purifies $\psi^x_A$.
Thus \eqref{eq:strict} applies with $R=F$ and $T=B'F$.
Using \eqref{eq:identity} and $\operatorname{rank}\psi^x_A\le d$ gives
\[
 S(BB')_{\omega^x}
 \ge \wh_\N(\psi^x_A)+\wh_\M(\psi^x_{A'})
      +\frac{4\kappa}{d}t_x^2 .
\]
Let $\bar\rho=\sum_xq_x\psi^x$. By subadditivity of the entropy of
the average output and convexity of the two roofs,
\begin{align*}
 I(X:BB')_\omega
 &\le \chi_\N(\bar\rho_A)+\chi_\M(\bar\rho_{A'})
       -\frac{4\kappa}{d}\sum_xq_xt_x^2\\
 &\le \chi(\N\otimes\M)-\frac{4\kappa}{d}\sum_xq_xt_x^2 ,
\end{align*}
where the last step uses \eqref{eq:exact}. Hence the premise of
\eqref{eq:nearoptimal} implies $\bar t:=\sum_xq_xt_x\to0$.

For each signal, the chain rule and duality of conditional mutual
information on the pure output give
\begin{align*}
 I(A:B')_{\xi^x}-I(B:B')_{\omega^x}
 &= I(E:B'|B)_{\omega^x}
  = I(E:B'|F)_{\omega^x}
 \le I(E:B'F)_{\omega^x}.
\end{align*}
The marginal on $B'F$ has rank at most $d$. On its support, apply
the continuity bound for $S(B'F|E)$ \cite[Lemma~2]{winter} to
$\omega^x_{EB'F}$ and the product of its marginals. It gives
\[
 I(E:B'F)_{\omega^x}\le
 2t_x\log_2 d+(1+t_x)h_2\!\left(\frac{t_x}{1+t_x}\right),
\]
where $h_2$ is the binary entropy. The right side is concave in
$t_x$ and vanishes at zero. Averaging and applying Jensen's
inequality proves \eqref{eq:nearoptimal}. The cited theorem now
gives \eqref{eq:second} for both error criteria.
\end{proof}

\subsection{Why the exponent is linear in the input dimension}\label{sec:map}
An estimate on $I(E:R)$ that depends only on the noise level cannot
prove \eqref{goal}. Both terms on the right can be arbitrarily small.
The difficulty is to recover the logarithmic contribution of a small
eigenvalue with coefficient one. For example, if $Z$ is binary with
probabilities $1-p,p$ and the conditional states have disjoint
supports, the information about $Z$ is $p\log_2(1/p)+O(p)$. A constant
factor loss in the leading term cannot be absorbed by an $O(p)$ bound.

The proof uses a measurement on the input and an ensemble of the
same marginal $\pi=\xi_A$. These can be chosen independently.
The measurement lower bounds $J^{\rightarrow}(A:R)$, while the ensemble lower
bounds $\chi_{\N^c}(\pi)$. The choice of which logarithm to estimate
with each of the two terms is the main issue.

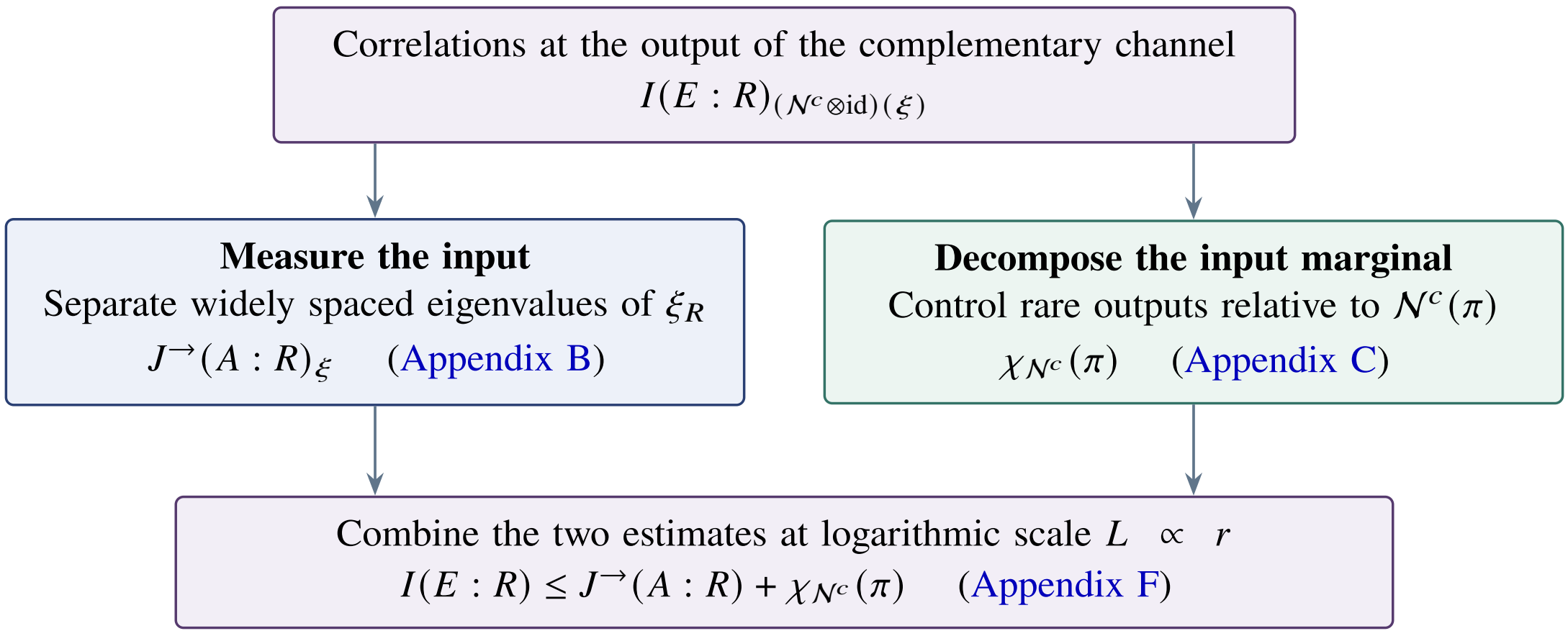
\begin{figure}[H]
\centering
\begin{tikzpicture}[
 every node/.style={align=center,font=\small},
 block/.style={rounded corners=2pt,draw,inner xsep=4pt,inner ysep=6pt,line width=.65pt},
 arr/.style={-{Stealth[length=2.1mm]},draw=papergrayframe,line width=.7pt}]
 \node[block,draw=paperpurple,fill=paperpurplefill,text width=91mm] (top) at (0,0)
  {Correlations at the output of the complementary channel\\[1pt]
   \mbox{$I(E:R)_{(\N^c\otimes\id)(\xi)}$}};
 \node[block,draw=paperblue,fill=paperbluefill,text width=65mm] (ref) at (-3.76,-2.18)
  {\textbf{Measure the input}\\
   Separate widely spaced eigenvalues of $\xi_R$\\[2pt]
   \mbox{$J^{\rightarrow}(A:R)_\xi$} \quad (\cref{sec:measurement})};
 \node[block,draw=paperteal,fill=papertealfill,text width=65mm] (env) at (3.76,-2.18)
  {\textbf{Decompose the input marginal}\\
   Control rare outputs relative to $\N^c(\pi)$\\[2pt]
   $\chi_{\N^c}(\pi)$ \quad (\cref{sec:rvcost})};
 \node[block,draw=paperpurple,fill=paperpurplefill,text width=109mm] (end) at (0,-4.48)
  {Combine the two estimates at logarithmic scale $L\propto r$\\[1pt]
   \mbox{$I(E:R)\le J^{\rightarrow}(A:R)+\chi_{\N^c}(\pi)$} \quad (\cref{sec:closing})};
 \draw[arr] (top.south -| ref.north) -- (ref.north);
 \draw[arr] (top.south -| env.north) -- (env.north);
 \draw[arr] (ref.south) -- (end.north -| ref.south);
 \draw[arr] (env.south) -- (end.north -| env.south);
\end{tikzpicture}
\caption{Two estimates for the same input state. The individual terms
need not bound the mutual information separately. The proof combines
them before optimizing over the input.}\label{fig:map}
\end{figure}

To see the dimension dependence, diagonalize $\pi=\sum_j p_j\ket j\bra j$,
put $g_j=\N^c(\ket j\bra j)$ and $g=\sum_jp_j g_j$. The elementary
bound $g_j\le g/p_j$ is too weak if $p_j$ is arbitrarily small.
Fix a large numerical $K$. The part with $p_j>1/(rK)$ already obeys
$\sum_j g_j\le rK g$, where the sum is over these indices. On the
remaining indices we remove only singular components that are large
relative to $g$. Each retained factor $Y_j$ then satisfies
$Y_jY_j^\dagger\lesssim K g$. Thus their \emph{total} cost, including
the unmodified indices, is $O(rK)g$.
The removed terms are restored in \cref{sec:restore}; their logarithm
is covered by the ensemble bound without a factor of $r$.
The measurement bound leaves a positive term proportional to the
logarithmic cutoff $L$ for correlations across separated reference
eigenvalues. Taking $L$ proportional to $r$ offsets the linear cost
above. This is the source of the exponential threshold.

\section{Proof of the bounds on the stability radii}\label{sec:upper}
The proofs of \cref{main,th:second} give a common lower bound
$2^{-bd}$ for all three radii for every $d\ge2$. Since $\Rs$ and
$\Rtwo$ are at most $\Rc$, it remains to bound $\Rc$ from above.
We do so by constructing a channel for which two uses already
violate \eqref{eq:self}.

\begin{boxproposition}[A two-use advantage near the identity]\label{th:upper-eps}
For every sufficiently large $d$, there is a random unitary
channel $\R$ on $\mathbb C^d$ such that, at time $p=\pdim=2^{-d/1000}$,
the unital Lindblad evolution $\N=e^{p(\R-\id)}$ satisfies
\[
 \tfrac12\|\N-\id\|_\diamond\le p,\qquad
 \chi(\N^{\otimes 2})>2\chi(\N).
\]
\end{boxproposition}

The construction uses symmetric unitaries. On a maximally entangled
input, a single error gives the same state whichever subsystem it
acts on. This removes one bit of uncertainty about the error location.
On a single input, we must show that the entropy lost to overlaps
among the possible outputs is strictly less than this saving.

\subsection{One use versus two uses}
Write $P_x=xx^\dagger$ for a unit vector $x$. We first state the
geometric estimate used in the construction.

\begin{boxlemma}[Uniform overlap bounds]\label{lem:random}
For all sufficiently large $d$, there exist $k=\lfloor d/8\rfloor$
unitaries $V_i=V_i^{\mathsf T}$ on $\mathbb C^d$ such that for every
unit vector $x$,
\begin{equation}\label{eq:overlaps}
 F(x):=\sum_{i=1}^k|\langle x,V_ix\rangle|^2\le25,\qquad
 B(x):=\frac1k\sum_{i\ne j}|\langle V_ix,V_jx\rangle|^2\le\frac58 .
\end{equation}
\end{boxlemma}

\begin{proof}[Proof of \cref{th:upper-eps} assuming \cref{lem:random}]
Choose the unitaries in \cref{lem:random} and put
\[
 \R(\rho)=\frac1k\sum_{i=1}^k V_i\rho V_i^\dagger,\qquad
 \Phi=(1-p)\id+p\R .
\]
The entropy of the distribution $q=(1-p,p/k,\ldots,p/k)$ of unitaries
in $\Phi$ is $H(q)=h_2(p)+p\log_2 k$, where $h_2$ is binary entropy.
Write $S_{\min}(\Phi)=\min_x S(\Phi(P_x))$.

\paragraph{One use.}
For input $P_x$, let $Z$ record whether a jump occurred and let $B'$
be the output system. Measuring $\{P_x,I-P_x\}$ and guessing no jump
on outcome $P_x$ has error probability $pF(x)/k$. By data processing
and the binary Fano inequality,
\[
 h_2(p)+pS(\R(P_x))-S(\Phi(P_x))
      =H(Z|B')\le h_2\big(pF(x)/k\big).
\]
Moreover, $\Tr[\R(P_x)^2]=(1+B(x))/k$. Since
$S(\rho)\ge-\log_2\Tr\rho^2$, we have
\begin{align*}
 H(q)-S(\Phi(P_x))
 &\le p\log_2(1+B(x))+h_2\big(pF(x)/k\big)\\
 &\le p\left[\log_2(13/8)+\frac{25}{k}
                 \log_2\!\left(\frac{ek}{25p}\right)\right].
\end{align*}
Here we used $h_2(u)\le u\log_2(e/u)$ and $25p/k<1/2$.
Since $k/d\to1/8$ and $\log_2(1/p)=d/1000$, the bracket tends to
$\log_2(13/8)+1/5<1$. Thus, for some fixed $\eta>0$ and all
sufficiently large $d$,
\begin{equation}\label{eq:one-jump}
 S_{\min}(\Phi)\ge H(q)-(1-\eta)p .
\end{equation}

\paragraph{Two uses.}
Let $\ket{\Omega}=d^{-1/2}\sum_{j=1}^d\ket j\otimes\ket j$ and
$\Omega=\ket{\Omega}\bra{\Omega}$. Symmetry gives
\[
 (V_i\otimes I)\ket{\Omega}
   =(I\otimes V_i^{\mathsf T})\ket{\Omega}
   =(I\otimes V_i)\ket{\Omega}.
\]
In the pure-state mixture for $\Phi^{\otimes2}(\Omega)$ we may merge
the two one-jump outcomes for each $i$. They are equiprobable, so
the Shannon entropy drops by exactly one bit conditional on a single
jump, an event of probability $2p(1-p)$. Hence
\[
 S(\Phi^{\otimes2}(\Omega))\le 2H(q)-2p(1-p).
\]
Together with \eqref{eq:one-jump} this gives an entropy gap of at
least $2p(\eta-p)$ below $2S_{\min}(\Phi)$.

\paragraph{Passage to a semigroup.}
The generator $\R-\id$ has Lindblad operators $V_i/\sqrt k$, and
\[
 \N=e^{-p}\sum_{j\ge0}\frac{p^j}{j!}\R^j,\qquad
 \tfrac12\|\N-\id\|_\diamond\le1-e^{-p}\le p.
\]
The mixtures defining $\N$ and $\Phi$ have common weight at least
$(1-p)+pe^{-p}\ge1-p^2$ on the zero- and one-jump terms.
Their tensor squares therefore have common weight at least $1-2p^2$.
For two states of dimension $D$ with a common component of weight
$1-u$, concavity and the entropy bound for a binary mixture show that
their entropies differ by at most $h_2(u)+u\log_2 D$.
Thus at either blocklength the entropy changes uniformly by at most
$h_2(2p^2)+2p^2\log_2(d^2)=o(p)$. We obtain
\begin{equation}\label{eq:gap-Y}
 S(Y)<2S_{\min}(\N),\qquad Y=\N^{\otimes2}(\Omega).
\end{equation}

\paragraph{From output entropy to Holevo information.}
Let $\sigma$ be the average output of an optimal ensemble for $\N$,
and put $\tau=\sigma\otimes\sigma$. Since $\N$ is unital, both
marginals of $Y$ are $I/d$. Hence
\begin{align*}
 D(Y\Vert\tau)
 &=2\log_2 d+2D(I/d\Vert\sigma)-S(Y)\\
 &>2\big(\log_2 d-S_{\min}(\N)\big)\ge2\chi(\N).
\end{align*}
If $\sigma$ is singular, the relative entropy on the left is infinite.
Add $\Omega$ with probability $s$ to the product of two optimal
ensembles. Its new average output is $\tau_s=(1-s)\tau+sY$, and
the Holevo information is
\[
 (1-s)2\chi(\N)+(1-s)D(\tau\Vert\tau_s)+sD(Y\Vert\tau_s).
\]
By lower semicontinuity, $D(Y\Vert\tau_s)>2\chi(\N)$ for all
sufficiently small $s>0$. This proves the strict inequality.
\end{proof}

\subsection{Symmetric random unitaries}
\begin{proof}[Proof of \cref{lem:random}]
Take independent Haar unitaries $U_i$ and set $V_i=U_i^{\mathsf T}U_i$.
We first bound the exponential moments of a quadratic form in
$y=V_i x$ for fixed unit $x$. We then control the two sums in
\eqref{eq:overlaps} and pass to all $x$ by a single net argument.

\paragraph{A moment bound.}
Write $V=U^{\mathsf T}U$, $n=d/2$, and $Q(v)=v^{\mathsf T}Vv$.
For any unit $v$, $Uv$ is uniform on the complex unit sphere. We claim
that for each integer $m\ge0$,
\[
 \E |Q(v)|^{2m}
   =\frac{4^m m!(d/2)_m}{(d)_{2m}}
   =\frac{m!}{((d+1)/2)_m}\le\frac{m!}{n^m},
\]
where $(a)_m$ denotes the rising factorial.
Indeed, for a standard complex Gaussian $g$ with independent real
and imaginary parts of variance $1/2$ in each coordinate,
\[
 \E e^{s\operatorname{Re}(g^{\mathsf T}g)}
 =(1-s^2)^{-d/2},\qquad |s|<1.
\]
By circular symmetry, the coefficient of $s^{2m}$ on the left
is $\E|g^{\mathsf T}g|^{2m}/(4^m(m!)^2)$. Comparing coefficients and
dividing by $\E\|g\|^{4m}=(d)_{2m}$ proves the claim, since the
direction and norm are independent.

For unit $w,x$, polarize:
$4w^\dagger Vx=Q(\bar w+x)-Q(\bar w-x)$.
The triangle inequality in $L^{2m}$ for $m\ge1$ and
$\|\bar w+x\|^2+\|\bar w-x\|^2=4$ give, after scaling $w$,
\[
 \E|w^\dagger y|^{2m}\le m!\|w\|^{2m}/n^m,\qquad y=Vx .
\]
Take $w=H^{1/2}z$ for $0\le H<I$ and an independent standard complex
Gaussian $z$. Conditional on $y$,
$\E_z|w^\dagger y|^{2m}=m!(y^\dagger Hy)^m$. Summing the moment
bounds with weights $n^m/m!$ after cancelling $m!$ gives
\begin{equation}\label{eq:detmgf}
 \E e^{ny^\dagger Hy}\le \E_z e^{z^\dagger H z}=\det(I-H)^{-1}.
\end{equation}

\paragraph{The overlap sums at a fixed input.}
Let $y_i=V_ix$. Taking $H=(9/10)P_x$ in \eqref{eq:detmgf} and
using independence gives
\begin{equation}\label{eq:F-tail}
 \Pr\{F(x)\ge16\}\le10^k e^{-(9/10)16n}.
\end{equation}
For the second sum put $S_j=\sum_{i=1}^j y_i y_i^\dagger$ and
$T_j=\Tr S_j^2-j$. Then $T_0=0$, $T_k=kB(x)$ and
$T_{j+1}-T_j=2y_{j+1}^\dagger S_j y_{j+1}\ge0$.
Stop this process the first time $T_j\ge 2k/5$, keeping its value
constant thereafter, and denote the stopped process by $\widetilde T_j$.
Before stopping, with $t=1/(4\sqrt k)$,
\[
 t\|S_j\|_{\op}\le t\sqrt{j+T_j}\le\sqrt{7/5}/4<1/3 .
\]
Apply \eqref{eq:detmgf} conditionally with $H=tS_j$. Since
$-\ln(1-u)\le4u/3$ for $0\le u\le1/3$ and $\Tr S_j=j$, we have
\[
 \E\!\left[
 e^{(nt/2)(\widetilde T_{j+1}-\widetilde T_j)}
 \,\middle|\,y_1,\ldots,y_j\right]\le e^{4tj/3}.
\]
After stopping the same bound holds trivially. Iterating and applying
Markov's inequality gives
\[
 \Pr\{B(x)\ge2/5\}=\Pr\{\widetilde T_k\ge2k/5\}
 \le \exp\!\left[-tk\left(\frac n5-\frac{2(k-1)}3\right)\right].
\]
The bracket is at least $d/60$, so this probability decays as
$O(\exp(-c d^{3/2}))$ for an absolute $c>0$.

\paragraph{Uniformity in the input.}
We can choose a Euclidean $1/10$-net of the complex unit sphere of size at most
$21^{2d}$ by packing disjoint balls of radius $1/20$ around a maximal
separated set. Since $2\ln21+(\ln10)/8<7.2$, the union bound and
\eqref{eq:F-tail} show that with positive probability both $F\le16$
and $B\le2/5$ hold on the net for all sufficiently large $d$.

Each of $\sqrt{F(x)}$ and $\sqrt{B(x)}$ is of the form
$\|L(P_x)\|_2$ for a linear map $L$, by writing each inner product
as a trace against $P_x$. If $M=\sup_x\|L(P_x)\|_2$, spectral
decomposition gives $\|L(X)\|_2\le M\|X\|_1$ for Hermitian $X$.
For a nearest net point $v$, $\|P_x-P_v\|_1\le2\|x-v\|\le1/5$.
Hence $M$ is at most $5/4$ times the maximum on the net.
Squaring gives $F\le25$ and $B\le5/8$ everywhere.
\end{proof}

This proves \cref{th:upper-eps}. Taking the identity decoder gives
$\rec(\N)\le\pdim$, completing the proof of \eqref{eq:radii}
and \cref{cap}.

\section{Two descriptions of low noise}\label{sec:comparison}
We give the precise relation between the noise parameters in
\cref{tab:radii} and then specialize the results to continuous-time
evolutions.

\subsection{Recovery error and coherent information}\label{sec:deficit}
\begin{boxproposition}[Changing the noise parameter]\label{prop:def}
Let $d\ge2$, $e=\rec(\N)$ and $\delta=\eD(\N)$, in bits for the latter. Then
\begin{equation}\label{eq:convert}
 e\le d(1-2^{-\delta}),\qquad
 \delta\le h_2(e)+e\log_2(d^2-1),
\end{equation}
where $h_2$ is binary entropy in bits.
\end{boxproposition}
\begin{proof}
Purify an input $\sigma$ attaining $\Qone(\N)$ using a reference $R$
of dimension $d$. Let $\tau_{RBE}$ be the pure Stinespring output.
Since $S(RE)_\tau=S(B)_\tau$,
\[
 D(\tau_{RE}\Vert (I_R/d)\otimes\tau_E)
 =\log_2 d+S(E)_\tau-S(B)_\tau=\delta.
\]
The bound $D(\rho\Vert\omega)\ge-2\log_2\|\sqrt\rho\sqrt\omega\|_1$
follows by Jensen's inequality in the two eigenbases, followed by
$\Tr\sqrt\rho\sqrt\omega\le\|\sqrt\rho\sqrt\omega\|_1$.
By Uhlmann's theorem \cite{uhl} there is a decoding isometry
$B\to A F$ such that the resulting purification has overlap at least
$2^{-\delta/2}$ with a maximally entangled vector on $RA$ times a
purification of $\tau_E$ on $EF$. We may enlarge $F$ as needed.
Projecting the joint environment $EF$ onto this last vector selects
a Kraus operator $K$ of the decoded channel with
$|\Tr K\sqrt{\sigma}|^2\ge d\,2^{-\delta}$, using the canonical
purification of $\sigma$. Thus $\Tr K^\dagger K\ge d\,2^{-\delta}$
by Cauchy--Schwarz.

Absorb the polar unitary into the decoder. Then $I\ge K\ge aI$ with
$a=\lambda_{\min}(K)$ and $1-a^2\le d(1-2^{-\delta})$. On an arbitrary
pure input $v$ including a reference, the input projector minus the
decoded output has trace zero and at most one positive eigenvalue.
For a unit vector $w$ write $z=|\langle w,v\rangle|$. Since
$\|K-(1+a)I/2\|_{\op}\le(1-a)/2$, the expectation of this
difference in $w$ is at most
\[
 z^2-\big[(1+a)z/2-(1-a)/2\big]_+^2\le1-a^2.
\]
The function is increasing on $[0,1]$. This bounds the half trace
distance and hence the recovery error.

For the other inequality send half of $\Omega$ through the optimally
decoded channel. The singlet infidelity $f$ is at most $e$. Twirling
by $\bar U\otimes U$ increases the conditional entropy by concavity.
The twirled state has spectrum $(1-f,f/(d^2-1),\ldots,f/(d^2-1))$
and a maximally mixed output marginal. Coherent information cannot
increase under decoding. Evaluating it at $I/d$ therefore gives
$\delta\le h_2(f)+f\log_2(d^2-1)$. Finally, $e\le1-d^{-2}$:
a decoder that always returns $I/d$ induces the uniform mixture of
$d^2$ Weyl conjugations, including the identity. The right side is
increasing up to this endpoint, proving \eqref{eq:convert}.
\end{proof}

\begin{boxcorollary}[Classical capacity at large coherent information]\label{cor:deficit}
If $\eD(\N)\le 2^{-bd}/d$ with $b$ as in \eqref{eq:radii},
then \eqref{eq:self}, \eqref{eq:exact} and \eqref{eq:second} hold.
For all sufficiently large $d$, the maximum deficit threshold satisfies
\[
 \max\bigl\{\delta\ge0:C(\N)=\chi(\N)\text{ whenever }
   \dim A=d,\ \eD(\N)<\delta\bigr\}=2^{-\Theta(d)} .
\]
The same order holds for the thresholds guaranteeing \eqref{eq:exact}
and \eqref{eq:second}, respectively.
\end{boxcorollary}
\begin{proof}
Since $1-2^{-\delta}\le\delta$, \cref{prop:def} gives
$\rec(\N)\le d\delta$. The proofs of \cref{main,th:second} give all
three conclusions for $\rec(\N)\le 2^{-bd}$. Conversely, the channels
in \cref{th:upper-eps} violate all three and satisfy
\[
 \eD(\N)\le h_2(\pdim)+\pdim\log_2(d^2-1)
 \le\pdim\big(\log_2(\mathrm e/\pdim)+2\log_2 d\big)=O(d\pdim).
\]
This proves the claimed exponential order.
\end{proof}

For sufficiently large $d$, these channels satisfy both
$\rec(\N)\le 10^{-5}/d$ and $\eD(\N)\le 1/(12d^2)$.
Either quantum capacity criterion in \cref{sec:introcomp}
therefore gives \eqref{eq:sep}.

\subsection{Arbitrary weak Lindblad noise}\label{sec:lindblad}
Let $\LL=-i[H,\cdot]+\cD_0$ be a Lindblad generator on $\mathbb C^d$
\cite{lind}. We impose no restriction on the Hamiltonian or on the
jump operators. Define $\U_t(\rho)=e^{-itH}\rho e^{itH}$.
\begin{boxcorollary}[Short-time additivity and second-order capacity]\label{cor:lind}
For every $t\ge0$ with $t\|\cD_0\|_\diamond/2\le 2^{-bd}$, the channel
$e^{t\LL}$ satisfies \eqref{eq:self}, \eqref{eq:exact} and \eqref{eq:second}.
For each conclusion separately, the supremum of times $T$ for which it
holds on $[0,T]$ for all generators with $\|\cD_0\|_\diamond\le2$
is $2^{-\Theta(d)}$.
\end{boxcorollary}
\begin{proof}
Use $\U_{-t}$ as the decoder. Duhamel's formula gives
\begin{align*}
 \rec(e^{t\LL})
 &\le\tfrac12\|e^{t\LL}-\U_t\|_\diamond\\
 &=\tfrac12\left\|\int_0^t \U_{t-s}\circ\cD_0\circ e^{s\LL}\,ds\right\|_\diamond
 \le \tfrac t2\|\cD_0\|_\diamond .
\end{align*}
The sufficient condition follows from the proofs of \cref{main,th:second}. Conversely, the
generator $\R-\id$ in \cref{th:upper-eps} has diamond norm at most
two and the resulting channel violates all three conclusions at $t=\pdim$.
\end{proof}

\section*{Acknowledgment}
\phantomsection
\addcontentsline{toc}{section}{Acknowledgment}
K.F. acknowledges partial support for this work from the National Natural Science
Foundation of China (Grant Nos.~92470113 and 12404569), the Shenzhen
Science and Technology Program (Grant Nos. \mbox{QNXMB20250701091826036} and
\mbox{JCYJ20240813113519025}), the Shenzhen Fundamental Research Program
(Grant No.~\mbox{JCYJ20241202124023031}), the Guangdong Provincial Quantum
Science Strategic Initiative (Grant Nos.~GDZX2603008 and GDZX2503001),
and the General R\&D Projects of the 1+1+1 CUHK-CUHK(SZ)-GDST Joint
Collaboration Fund (Grant No.~\mbox{GRDP2025-022}).

We used ChatGPT 6.3 Astra (OpenAI) to help develop the mathematical arguments
and to draft and revise the manuscript. We take full responsibility
for the content of this paper.

\Needspace{11\baselineskip}
\phantomsection
\addcontentsline{toc}{section}{References}
\begingroup
\linespread{1.00}
\endgroup
\clearpage
\appendix
\setlength{\abovedisplayskip}{7pt plus 2pt minus 1pt}
\setlength{\belowdisplayskip}{7pt plus 2pt minus 1pt}
\setlength{\abovedisplayshortskip}{3pt plus 1pt}
\setlength{\belowdisplayshortskip}{5pt plus 1pt}

\section*{Appendices}
We prove \cref{th:compare} by comparing the correlations that reach
the environment with two quantities evaluated at the input.
\Cref{sec:entropy} develops the entropy estimates needed when the
marginals have small eigenvalues. \Cref{sec:measurement} constructs
a measurement on the input, while \cref{sec:rvcost} constructs an
ensemble with the same input marginal. These give lower bounds on
$J^{\rightarrow}(A:R)$ and $\chi_{\N^c}(\xi_A)$, respectively.
\Cref{sec:setup,sec:restore} separate the part of the joint output
that admits a controlled entropy expansion and bound the cost of
restoring the remainder. \Cref{sec:closing} combines the estimates
and turns the remaining slack into the trace norm bound in
\eqref{eq:strict} needed for the second-order converse.

\section{Entropy estimates for the correlation criterion}\label[appendix]{sec:entropy}
The first lemma isolates the logarithmic part of $(\ln 2)D$ with its
quadratic coefficient $1/2$. The next two lemmas allow us to expand
around a rectangular factor whose row Gram matrix obeys an operator
bound. This avoids assuming an operator bound for the original state.

\paragraph{Notation and estimates to be combined.}
Fix $\xi_{AR}$ and compress the input to $\operatorname{supp}\xi_A$.
This changes neither term on the right of \eqref{goal}: every ensemble
of $\xi_A$ is supported there, and measurements restrict and extend on
this subspace. In the appendices $\Delta(\N^c)$ always denotes the diameter
of the restricted channel. Write $\pi=\xi_A$, $r=\operatorname{rank}\pi$,
$S=\xi_R$ and $g=\N^c(\pi)$. The symbol $S$ without a state argument
denotes the reference marginal. We work in eigenbases of the relevant
marginals, with $p_j$ the eigenvalues of $\pi$ and $s_i$ those of $S$.

Two cancellations are needed. In \eqref{resources} the measurement
pays for the matrix logarithm $\mathcal L_\xi(Q)$ up to a weighted
diagonal sum. The ensemble bound \eqref{eq:rvclow} pays for the
second logarithm $\mathcal P$ in \eqref{qr:rest}. Both coefficients
must be one. The four quantities left in \eqref{close} are the
squared norm $A$ removed by the spectral cut, the separated
correlations $H_{\rm sep}$, and the remainders $\mathcal V$ and
$\mathcal D$ of the two bounds. The diagonal sum costs a multiple
of $A$ and an arbitrarily small fraction of $\mathcal D$; the latter
also gives the trace norm term in \eqref{eq:strict}.

\paragraph{Conventions.}
Restrict to marginal supports and allow zero padding on auxiliary
column spaces. We write $\ln_+x=\max(0,\ln x)$, use the convention
$0\ln0=0$, and denote the Frobenius and operator norms by
$\|\cdot\|_{\F}$ and $\|\cdot\|_{\op}$, respectively.
For positive definite $G$ the Fr\'echet derivative of $\ln$
is $\mathcal T_G(Z)=\int_0^\infty (G+sI)^{-1}Z(G+sI)^{-1}\,ds$.
The notation $\lesssim$ means up to an absolute
constant unless a subscript is specified. Left and right
multiplication are denoted by $L_G,R_G$ and the Hilbert--Schmidt
inner product is $\langle X,Y\rangle=\Tr X^\dagger Y$.
Information quantities are in bits. The integral estimates use $\ln$,
so each information quantity compared to such an estimate carries the
factor $\ln 2$. For positive matrices of possibly different traces we set
\[
 D(P\Vert G)=\Tr P(\log_2 P-\log_2 G)-(\log_2 e)\Tr(P-G).
\]
Write
\[
 f(u,v)=\frac{\ln u-\ln v}{u-v},\quad f(u,u)=1/u,\quad
 h_G(Z)=\sum_{i,k}\frac{|Z_{ik}|^2}{g_i+g_k},
 \quad \K_G(Z)=\sum_{i,k}|Z_{ik}|^2 f(g_i,g_k)
\]
in the eigenbasis of $G>0$. The forms are decreasing in $G$,
by the inverse of $L_G+R_G$ and by the integral representation
$\K_G=\int_0^1 ((1-t)L_G+tR_G)^{-1}\,dt$ in quadratic-form notation.

Two elementary bounds will be used repeatedly. If $P,G\ge0$ and
$\Delta=P-G$, then, on the support of $P+G$,
\begin{equation}\label{eq:root}
 \|\sqrt P-\sqrt G\|_{\F}^2\le 8h_{P+G}(\Delta),\qquad
 \|\sqrt P-\sqrt G\|_{\F}^2\le 4h_G(\Delta)\quad(G>0).
\end{equation}
Indeed the Sylvester equation for the derivative of $\sqrt{G_t}$,
$G_t=(1-t)G+tP$, bounds its squared Frobenius norm by
$h_{G_t}(\Delta)$: the entrywise denominator is
$(\sqrt{g_i(t)}+\sqrt{g_k(t)})^2\ge g_i(t)+g_k(t)$.
Use $G_t\ge\min(t,1-t)(P+G)$ or $G_t\ge(1-t)G$ and integrate
the norm over $0<t<1$. Continuity gives the endpoints.

\Needspace{10\baselineskip}
\begin{boxlemma}[Relative entropy with a sharp logarithmic term]\label{lem:sharp}
Let $G>0$ and $P=G+L\ge0$. Then
\[
 (\ln 2)D(P\Vert G)-\tfrac12\K_G(L)\le\tfrac32 h_G(L).
\]
If also $P\le 2G$, the left side is bounded below by $-\tfrac32 h_G(L)$.
\end{boxlemma}

\begin{proof}
Put $R_s=(G+sI)^{-1}$ and $Z_s=R_s^{1/2}LR_s^{1/2}$.
The integral for the logarithm gives
\begin{align*}
 \Tr P(\ln P-\ln G)-\Tr L
 &=\int_0^\infty \Tr\big[P(R_s-(P+sI)^{-1})\big]\,ds-\Tr L\\
 &=\int_0^\infty \Tr\big[sR_s Z_s^2(I+Z_s)^{-1}\big]\,ds .
\end{align*}
Indeed, the first integrand equals
$\Tr[LR_s]+s\Tr[(P+sI)^{-1}-R_s]$.
Expanding $(I+Z_s)^{-1}=I-Z_s+Z_s^2(I+Z_s)^{-1}$ leaves the linear
term $\frac{d}{ds}\Tr[sLR_s]$, which integrates to $\Tr L$.
The first integral is valid even for singular $P$ by evaluating
the term with $(P+sI)^{-1}$ on the support of $P$.

Write $A_\pm$ for the positive and negative parts of a Hermitian
matrix $A$, both positive semidefinite. Since $I+Z_s\ge sR_s>0$,
in a unit eigenvector of $Z_s$ with eigenvalue $z<0$ the expectation
of $sR_s$ is at most $1+z$. Using $z^2/(1+z)=z^2-z^3/(1+z)$ yields
\[
 \Tr[sR_s Z_s^2(I+Z_s)^{-1}]
 \le \Tr[sR_s Z_s^2]+\Tr[(Z_s)_-^3] .
\]
Since $\frac{d}{ds}\Tr Z_s^2=-2\Tr[R_s Z_s^2]$, integration by parts
gives
\[
 \int_0^\infty\Tr[sR_s Z_s^2]\,ds
 =\frac12\int_0^\infty\Tr Z_s^2\,ds
 =\frac12\sum_{i,j}|L_{ij}|^2 f(g_i,g_j).
\]

For the remainder let $n_+(A)$ count the strictly positive eigenvalues,
including multiplicity. All negative eigenvalues of $Z_s$ exceed $-1$.
Integrating their counting function, using Sylvester's law of inertia
under congruence by $(G+sI)^{1/2}$, gives
\begin{align*}
 \int_0^\infty\Tr[(Z_s)_-^3]\,ds
 &=3\int_0^1 u^2\int_0^\infty n_+(-Z_s-uI)\,ds\,du\\
 &=3\int_0^1 u^2\int_0^\infty n_+(-L-uG-usI)\,ds\,du\\
 &=3\int_0^1 u\,\Tr[(-L-uG)_+]\,du .
\end{align*}
Set $h=\sum_{i,j}|L_{ij}|^2/(g_i+g_j)$ and let $Q$ be the positive
spectral projection of $-L-uG$. Cauchy--Schwarz in the eigenbasis
of $G$ and $Q^2=Q$ give
\[
 \Tr[(-L-uG)_+]
 =-\Tr QL-u\Tr QG
 \le\sqrt{2h\Tr QG}-u\Tr QG\le \frac{h}{2u}.
\]
This gives the upper bound. If $P\le2G$, then $Z_s\le I$.
Since $sR_s\le I$, the remainder is bounded below by
$-\int_0^\infty\Tr[(Z_s)_+^3]\,ds$. Applying the same counting
argument to $-L$ proves the lower bound.
\end{proof}

\Needspace{10\baselineskip}
\begin{boxlemma}[Entropy expansion for rectangular matrices]\label{lem:rect}
Let $X=Y+E$ be rectangular matrices of the same size, with
$XX^\dagger\le G$ and $G>0$. Put
$F(X)=\Tr XX^\dagger\ln(XX^\dagger)$, with $0\ln0=0$.
For the Hilbert--Schmidt inner product and left and right multiplication
operators $L$ and $R$, one has
\begin{align*}
 F(X)-F(Y)
 &-2\operatorname{Re}\langle E,Y(I+\ln(Y^\dagger Y))\rangle\\
 &\le \langle E,\ln(L_G+R_{Y^\dagger Y})E\rangle
       +5\|E\|_{\F}^2 ,
\end{align*}
where the linear term uses the continuous
extension of $y(1+\ln y^2)$ at zero on the singular values of $Y$.
\end{boxlemma}

\begin{proof}
We first treat square matrices with $Y$ invertible. Write their singular
value decompositions as
\[
 X=\sum_i x_i |u_i\rangle\langle v_i|,\qquad
 Y=\sum_j y_j |w_j\rangle\langle z_j|.
\]
For a fixed pair $i,j$ abbreviate $x=x_i$, $y=y_j$,
$U=\langle u_i|w_j\rangle$ and $V=\langle v_i|z_j\rangle$, and put
\[
 A=\langle u_i|E|z_j\rangle=xV-yU,\qquad
 B=\langle v_i|E^\dagger|w_j\rangle=xU-yV .
\]
The left side in the statement is the sum over $i,j$ of
\[
 (1+\ln y^2)|A|^2+g(x,y)|V|^2,\qquad
 g(x,y)=x^2\ln(x^2/y^2)-x^2+y^2 .
\]
Indeed $|A|^2+2y\operatorname{Re}(\bar U A)=x^2|V|^2-y^2|U|^2$,
and both overlap matrices are unitary.

Put $t=x/y$ and $b=\ln(1+t^2)$. For
$f_0(t)=t^2\ln t^2-t^2+1$ we have $f_0(1)=f_0'(1)=0$ and
$f_0''(s)=4+2\ln s^2\le4+2b$ between $1$ and $t$.
Taylor's formula gives $g(x,y)\le(2+b)(x-y)^2$, also at zero
by continuity. Since $(x-y)V=(xA+yB)/(x+y)$, convexity gives
\[
 g(x,y)|V|^2\le(2+b)\frac{x|A|^2+y|B|^2}{x+y}
 \le (2+b)|A|^2+2|B|^2 ,
\]
where the last step uses $\ln(1+t^2)\le2t$.

After summing, the logarithmic terms yield precisely
$\langle E,\ln(L_{XX^\dagger}+R_{Y^\dagger Y})E\rangle$
because $|u_i\rangle\langle z_j|$ diagonalize the superoperator
inside the logarithm. Both sums of squared entries, for $A$ and
for $B$, equal $\|E\|_{\F}^2$. Operator monotonicity of $\ln$ allows
us to replace $XX^\dagger$ by $G$. Now approximate singular $Y$ by
invertible matrices, keeping $X$ fixed: the right side is continuous
because $G>0$. For rectangular matrices pad both matrices by zeros to
make them square and extend $G$ by an identity on any additional rows.
The original rectangular matrix space is a reducing subspace of the
resulting superoperator, so the bound is unchanged.
\end{proof}

\begin{boxlemma}[Linearization on a rectangular factor]\label{lem:eeproject}
Let $W=YY^\dagger\le mG$ with $G=\diag(g_i)>0$ and $Y$ rectangular.
Put $\Delta=W-G$, $h_G(\Delta)=\sum_{i,j}|\Delta_{ij}|^2/(g_i+g_j)$
and let $\mathcal T_G$ be the derivative of $\ln$ at $G$.
Then
\begin{equation}\label{eq:gradproject}
 \|[(\ln W-\ln G)-\mathcal T_G(\Delta)]Y\|_{\F}^2
 \le 16(1+m)^2 h_G(\Delta).
\end{equation}
Here $(\ln W)Y$ is evaluated on the support of $W$. Moreover,
\begin{equation}\label{eq:resolvent-square}
 \int_0^\infty
 \|\sqrt G\,[(G+uI)^{-1}-(W+uI)^{-1}]Y\|_{\F}^2\,du
 \le 16 h_G(\Delta).
\end{equation}
\end{boxlemma}
\begin{proof}
In mixed eigenbases of $W$ and $G$, we write $w$ and $g$ for their
respective eigenvalues, repeated with multiplicity, and use these
letters as vector labels. We will use
\begin{equation}\label{eq:mixharm}
 \sum_{w,g}\frac{|\langle w|\Delta|g\rangle|^2}{w+g}
 \le 2\|\sqrt W-\sqrt G\|_{\F}^2\le 8h_G(\Delta).
\end{equation}
For the first bound use
$\langle w|\Delta|g\rangle=(w-g)\langle w|g\rangle$.
The second bound follows from \eqref{eq:root}.

\paragraph{The linear term.}
Use $R_D=(D+uI)^{-1}$ for $u>0$, with the dependence on $u$ suppressed.
The two resolvent identities for $R_G-R_W$ give
\[
 [(\ln W-\ln G)-\mathcal T_G(\Delta)]Y
 =-\int_0^\infty R_G\Delta R_G\Delta R_WY\,du .
\]
The formula is valid for singular $W$ since the columns of $Y$ are
in its support. Put
\[
 A=G^{-1/2}\Delta G^{-1/2},\qquad
 a_u=\sqrt{uG}\,R_G,\qquad b_u=\sqrt{uG}\,R_G\Delta R_WY.
\]
The right side equals $-\int_0^\infty a_u A b_u\,du/u$.
Since $\|A\|_{\op}\le 1+m$ and $\int_0^\infty a_u^2\,du/u=I$,
Cauchy--Schwarz, applied after pairing with a matrix of unit
Frobenius norm, bounds its squared norm by
\[
 (1+m)^2\int_0^\infty\|b_u\|_{\F}^2\,\frac{du}{u}
 =(1+m)^2\sum_{w,g}|\langle g|\Delta|w\rangle|^2
 \int_0^\infty\frac{gw\,du}{(g+u)^2(w+u)^2}.
\]
The scalar integral is zero for $w=0$ and at most $1/\max(g,w)$
otherwise, by bounding the factor for the larger eigenvalue by its
supremum and integrating the other. By \eqref{eq:mixharm},
$\int\|b_u\|_{\F}^2\,du/u\le16h_G(\Delta)$. This is
\eqref{eq:resolvent-square} by the resolvent identity and proves
\eqref{eq:gradproject} as well.

\end{proof}

\section{A measurement on the input}\label[appendix]{sec:measurement}
We first work only with the state $\xi_{AR}$. One measurement must
account for the matrix logarithm in \eqref{meas} with coefficient one
and leave a positive remainder for widely separated eigenvalues of
$S=\xi_R$. Work on the marginal supports and factor the blocks as
\[
 X_{jm}=\bra j\xi\ket m=U_jU_m^\dagger,\qquad
 D_{jm}=X_{jm}-\delta_{jm}p_jS,\qquad
 z^{ik}_{jm}=(D_{jm})_{ik}/\sqrt{p_ms_k}.
\]
Thus $\sum_jU_jU_j^\dagger=S$ and $\Tr X_{jm}=p_j\delta_{jm}$.
Let $J=J^{\rightarrow}(A:R)_\xi$ as in \eqref{eq:J}, and put
\[
 B=\sum_{jm}h_S(D_{jm}),\quad
 H=\sum_{s_i\le e^{-3L}s_k}\sum_{jm}|(D_{jm})_{ik}|^2/s_k,\quad
 w_{jm}=\min(1,\max(rp_j,p_j/p_m)).
\]
For a positive semidefinite matrix $Q$ on ordered pairs $(j,m)$ define
\[
 \mathcal L_\xi(Q)=\sum_{ik}\langle z^{ik},\ln(I+(s_k/s_i)Q)z^{ik}\rangle .
\]

\begin{boxlemma}[Measurement estimate]\label{measure}
There are absolute constants $c,C>0$ such that, if
$L\ge C\ln(2r)$ and $Q_{jm,jm}\le e^{-6L}p_m$, then
\begin{equation}\label{meas}
 \mathcal L_\xi(Q)+\frac{c}{r}\mathcal V+c L H
 \le (\ln 2)J+C\sum_{jm}w_{jm}Q_{jm,jm}.
\end{equation}
Here $\mathcal V=B+R_*+R+T$, with $R_*,R,T$ defined below.
\end{boxlemma}
We prove the lemma in four steps. The scalar $R$ below is distinct
from the reference system. Throughout the appendices $\operatorname{poly}(r)$
denotes a bound by $C_0(2r)^{b_0}$ for absolute constants that may
change between occurrences.

\subsection{Quadratic estimates for one measurement}
Put $P_j=U_jU_j^\dagger$, $U_j=\sqrt{P_j}W_j$ with
$W_jW_j^\dagger=I$, and $\widetilde U_j=\sqrt{p_j S}W_j$.
For each unordered pair $j,m$ take four rows
\[
 o_l=\frac{\sqrt{p_m}\bra j+z\sqrt{p_j}\bra m}{\sqrt{p_j+p_m}},
 \qquad z\in\{1,-1,\mathrm i,-\mathrm i\},
 \qquad a_l=(p_j+p_m+1/r)/16.
\]
Complete $\sum_l a_l o_l^\dagger o_l=I$ by singleton rows $\bra j$.
Each singleton weight is at least $1/2$, since a pair consumes at
most $(p_m+1/r)/4$ on $j$. Write
\[
 A_l=\sum_j o_{lj}U_j,\quad B_l=A_l A_l^\dagger\le S,\quad
 u_l=\Tr B_l=\sum_j|o_{lj}|^2p_j,\quad
 R'_l=h_{B_l+u_l S}(B_l-u_lS).
\]
Then $J\ge\sum_l a_l D(B_l\Vert u_lS)$, $\sum_l a_l=r$,
$\sum_l a_lu_l=1$, and $u_l\le2p_j$ whenever $o_{lj}\ne0$.
We claim
\begin{align}
 R&=\sum_j h_{P_j+p_j S}(P_j-p_jS),\qquad
 R_*=\sum_l a_l R'_l,\qquad R\le2R_*,\notag\\
 T&=\sum_{j\ne m}h_S(\widetilde U_j\widetilde U_m^\dagger)/(p_j+p_m),
 \qquad B+T\lesssim r R_* .\label{seed}
\end{align}
The first bound follows from the singleton rows. For the second use
\begin{equation}\label{eq:row-harmonic}
 h_G(DD^\dagger-G)\le6\|D-C\|_{\F}^2
 \qquad(DD^\dagger\le2G,\ CC^\dagger=G,\ G>0).
\end{equation}
Indeed expand the difference as $D(D-C)^\dagger+(D-C)C^\dagger$
and use $1/g_i$ and $1/g_k$, respectively, in the two harmonic sums.

Let $\widehat A_l=\sum_j o_{lj}\widetilde U_j$ and
$C_l=\sqrt{u_l S}W'_l$, where $A_l=\sqrt{B_l}W'_l$ and
$W'_l(W'_l)^\dagger=I$ after padding. Since each row has at most two nonzero entries,
$\widehat A_l\widehat A_l^\dagger\le2u_lS$. By \eqref{eq:root} and
the resolution of the identity,
\[
 \sum_l a_l\|\widehat A_l-A_l\|_{\F}^2
 =\sum_j\|\widetilde U_j-U_j\|_{\F}^2\le8R,\qquad
 \sum_l a_l\|A_l-C_l\|_{\F}^2\le8R_* .
\]
Thus $\sum_l a_l h_{u_l S}(\widehat A_l\widehat A_l^\dagger-u_lS)
\lesssim R_*$ by \eqref{eq:row-harmonic}. For each pair,
$u_l=2p_jp_m/(p_j+p_m)$, and summing the harmonic forms over its
four phases before weighting gives exactly
$4h_S(\widetilde U_j\widetilde U_m^\dagger)/(p_j+p_m)$.
As $a_l\ge1/(16r)$, this proves $T\lesssim rR_*$.
Finally, expand $X_{jm}-\widetilde U_j\widetilde U_m^\dagger$
as $U_j(U_m-\widetilde U_m)^\dagger+
(U_j-\widetilde U_j)\widetilde U_m^\dagger$ and use the same
one-sided weights, with $U_jU_j^\dagger,\widetilde U_m\widetilde U_m^\dagger
\le S$. This gives $B\lesssim rR+T$, proving \eqref{seed}.

\subsection{The integral cut}
Embed $Q,z$ on the first index by the isometry $O_{lj}=\sqrt{a_l}o_{lj}$,
writing $Q',z'$ for their images. This preserves the logarithmic sum.
Let $q=e^{-6L}$. By the two-entry support of each row,
\[
 d_{lm}:=Q'_{lm,lm}\le2a_l q p_m,\qquad
 z'^{ik}_{lm}=\sqrt{a_l}(A_lU_m^\dagger-o_{lm}p_mS)_{ik}/\sqrt{p_m s_k}.
\]
Set $M=e^L$, $\alpha=M^{-3}$ and $\lambda_m=\min(1,np_m)$, where
$n=r[r+4\binom{r}{2}]=r^2(2r-1)$ is the number of coordinates $(l,m)$.
Call a column heavy if $\lambda_m=1$ and light otherwise.
The cutoff ensures $\lambda_m/p_m\le n$ and, on light columns,
$np_m\le1$. Define
\[
 H_l(v)=\one_{\{B_l>e^2u_l v\}} A_l,\quad
 L_l(v)=A_l-H_l(v),\quad \Pi_v=\one_{\{S\le v\}} .
\]
These are right singular truncations of $A_l$, so
\[
 H_l^\dagger S^{-1}H_l\le I,\qquad
 \int_0^\infty L_l(v)^\dagger L_l(v)\,\frac{dv}{v^2}\le e^2u_l I .
\]

Represent the logarithm by integrating $s_kQ'(tI+s_kQ')^{-1}$
over $t\ge s_i$ against $dt/t$. Completing the square gives
\begin{equation}\label{split}
 \langle z',s_k Q'(tI+s_kQ')^{-1}z'\rangle
 \le \|b\|^2+\frac{s_k}{t}\langle z'-b,Q'(z'-b)\rangle
\end{equation}
for every $b$. For $v=t/\lambda_m$ take
\[
 b_{lm}=\sqrt{a_l/p_m}\,(H_l(v)U_m^\dagger S^{-1/2})_{ik}
\]
if $s_k\ge v/\alpha$ and either $m$ is heavy or $u_l\le p_m$;
otherwise take $b_{lm}=0$. We first bound the squared norm term,
changing variables to $v$ separately for each $m$.

For fixed $v$ set $P_v=\one_{\{S\ge Mv\}}$ and $F_m=W_m^\dagger P_v$.
Choose isometries $F'_m$ on $P_v$ with mutually orthogonal ranges,
extended by zero off $P_v$, such that
\begin{equation}\label{pol}
 \int_0^\infty\sum_m p_m\|F_m-F'_m\|_{\F}^2\,dv\lesssim T/M .
\end{equation}
Indeed concatenate $F=[F_1\ \cdots\ F_r]$ on these domains, put
$D_0=\bigoplus_m p_m I$ and take the polar isometry of $F\sqrt{D_0}$,
padding for the kernel. By \eqref{eq:root} the squared change is at most
$8h_{D_0}(\sqrt{D_0}(F^\dagger F-I)\sqrt{D_0})$.
Only off-diagonal blocks occur and each entry integrates with factor
$\min(s_i,s_k)/M\le2s_i s_k/[M(s_i+s_k)]$, proving \eqref{pol}.
Consequently
\[
 G_m=(U_m^\dagger S^{-1/2}-\sqrt{p_m}F'_m)P_v,\qquad
 \int_0^\infty\sum_m\|G_m\|_{\F}^2\,dv\lesssim (R+T)/M ,
\]
by inserting $\widetilde U_m$ and using $\int_0^\infty P_v\,dv=S/M$.

Let $b'_{lm}=\sqrt{a_l}(H_l(v)F'_m)_{ik}$ on the same masks as $b$,
and zero elsewhere. In the next display, sums include $i,k,l,m$,
with $s_i\le\lambda_m v$ and weight $\gamma=p_m v/s_i$. Then
\[
 \int\sum\gamma |b_{lm}-b'_{lm}|^2\,\frac{dv}{v}
 \lesssim r(R+T)/M,\qquad
 \int\sum\gamma^{-1}|b'_{lm}|^2\,\frac{dv}{v}
 \lesssim rn R_* .
\]
The first inequality uses $H_l^\dagger S^{-1}H_l\le I$ and $\sum_l a_l=r$.
For the second drop the column mask and use contractivity of $F'_m$.
Integrating $s_i/(p_m v)$ over $v\ge s_i/\lambda_m$ against $dv/v$
leaves at most
\[
 \sum_{lm}a_l\frac{\lambda_m}{p_m}
 \sum_{i,\beta:\,\beta>e^2u_l s_i}
 \beta|\langle i|\beta\rangle|^2
 \lesssim rn R_* ,
\]
where $\beta$ indexes eigenvalues of $B_l$; use
$\beta\lesssim(\sqrt\beta-\sqrt{u_l s_i})^2$ on this range
and \eqref{eq:root}. Since $\gamma^{-1}\le n$, expanding the
square and applying Cauchy--Schwarz bounds the error in replacing
$b$ by $b'$ from above by $\operatorname{poly}(r)M^{-1/2}R_*$.

Enlarge the row mask to $s_i\le v$. The column mask still excludes
the interval $Mv\le s_k\le M^2v$. Orthogonality therefore bounds
the integrated first term of \eqref{split}, apart from the preceding
error, by
\begin{align}
 &\sum_l a_l\int\|\Pi_v H_l(v)\|_{\F}^2\,\frac{dv}{v}-E
 \le(\ln 2)\sum_l a_l D(B_l\Vert u_l S)-R_*/2-E,\label{unused}\\
 &E=\sum_{lm}a_l\int\|\Pi_v H_l(v)F'_m Q_v\|_{\F}^2\,\frac{dv}{v},
 \qquad Q_v=\one_{\{Mv\le S\le M^2v\}} .\notag
\end{align}
Indeed, in the mixed eigenbases of $B_l$ and $u_lS$ use
$x\ln(x/y)-x+y-x\ln_+(x/(e^2y))\ge (x-y)^2/[2(x+y)]$.
The quadratic sum dominates $R'_l/2$ since
$L_{B_l}+R_{u_lS}\le L_{B_l+u_lS}+R_{B_l+u_lS}$.

\subsection{Using the omitted columns}
We show $E\ge c L H-\operatorname{poly}(r)(1+L)R_*/M$.
Decrease the singleton weights to $p_j/4$ and the pair weights to
$(p_j+p_m)/16$ per phase, denoting them by $\bar a_l$. Put
$G'_l=\sum_m\overline{o_{lm}}G_m Q_v$. Since
$(\overline{o_{lm}}\sqrt{p_m/u_l})_m$ is a unit vector,
Cauchy--Schwarz on the column index gives
\[
 E\ge\sum_l\frac{\bar a_l}{u_l}\int
 \|\Pi_v H_l(v)(A_l^\dagger S^{-1/2}Q_v-G'_l)\|_{\F}^2\,\frac{dv}{v}.
\]
Replace $H_l$ by $A_l$. For the part containing $G'_l$ the squared
cost is $O((R+T)/M)$, since $\|L_l(v)\|_{\op}^2\le e^2u_l v$
and $\sum_l a_l\|G'_l\|_{\F}^2\le\sum_m\|G_m\|_{\F}^2$.
For the other part drop $\Pi_v$ and use
$L_l(v)A_l^\dagger=\one_{\{B_l\le e^2u_l v\}}B_l$. In the mixed
eigenbases, for $\beta\le e^2u_l v$ and $s_k\ge Mv$,
\[
 \frac{\beta^2}{u_ls_k}\lesssim M^{-2}(\sqrt\beta-\sqrt{u_ls_k})^2 .
\]
Thus the squared cost is $O(LR_*/M^2)$ by \eqref{eq:root}, since
the interval for $v$ has logarithmic length $L$.

For each singleton the coefficient $\bar a_l/u_l$ is $1/4$.
For each pair sum over its phases and keep only the two nonconstant
Fourier coefficients. For each ordered pair $j\ne m$ the squared
norm of $\Pi_v(X_{jm}S^{-1/2}Q_v-U_j G_mQ_v)$ has coefficient
\[
 \frac{p_j+p_m}{4u_l}\frac{p_jp_m}{(p_j+p_m)^2}=\frac18 .
\]
Dropping $U_j G_m Q_v$ costs $O(r(R+T)/M)$ in squared norm by
$\|\Pi_v U_j\|_{\op}^2\le v$. Here each replacement uses
$\|A-B\|^2\ge\|A\|^2/2-\|B\|^2$. Whenever $s_i\le M^{-3}s_k$,
the full interval $[s_k/M^2,s_k/M]$ contributes. Since $i\ne k$
there, $(X_{jm})_{ik}=(D_{jm})_{ik}$, proving the bound on $E$.

\subsection{The residual term}
We bound the second term of \eqref{split} integrated over $t\ge s_i$
against $dt/t$ and summed over $i,k$. Splitting the residual into
a fixed number of parts costs only a numerical factor. When we use
$Q'\le n\operatorname{diag}Q'$, a numerator $Z_{ik}(t)$ in a coordinate
$\sqrt{a_l}(Z(t))_{ik}/\sqrt{p_ms_k}$ costs at most
\begin{equation*}
 \frac{n a_l d_{lm}}{p_m}\sum_{ik}\int_{s_i}^\infty
       |Z_{ik}(t)|^2\frac{dt}{t^2},
\end{equation*}
with the corresponding masks. We avoid this factor $n$ in two cases.

\paragraph{Heavy columns.}
For $t>\alpha s_k$ use the diagonal bound on the centered numerator.
As $d_{lm}\le2qp_m$, $1/\max(s_i,\alpha s_k)\le
2/[\alpha(s_i+s_k)]$ and $O$ is isometric, the total is
$O(nq B/\alpha)$. For $t\le\alpha s_k$ we have $i\ne k$ and the
residual numerator is exactly $L_l(t)U_m^\dagger$.
For each row $f$ of $\sqrt{Q'}$ the masks here are independent of
$l,m$ on the heavy columns. Drop them after summing inside the norm:
\[
 \int_0^\infty\Big\|\sum_l\sqrt{a_l}L_l(t)
 \sum_{m\ {\rm heavy}} f_{lm}U_m^\dagger/\sqrt{p_m}
 \Big\|_{\F}^2\frac{dt}{t^2}
 \le 2e^2\sum_{lm}\min(1,r u_l)|f_{lm}|^2 .
\]
Use Cauchy--Schwarz with probability weights $a_l(u_l+1/r)/2$,
the low singular integral and Hilbert--Schmidt orthonormality of
$U_m^\dagger/\sqrt{p_m}$. This keeps the factor in front of $u_l$
linear in $r$.

\paragraph{Light columns.}
Write $w(u,p)=\min(1,\max(ru,u/p))$. Centering costs at most
$n a_l |o_{lm}|^2 p_m d_{lm}$ per coordinate by direct integration
on $i=k$. This is at most $w(u_l,p_m)d_{lm}$ since
$|o_{lm}|^2p_m\le u_l$ and $np_m\le1$.
For $u_l>p_m$ use the entire uncentered term. For each $f$ its cost is
\[
 \Big\|S^{-1/2}\sum_l\sqrt{a_l}A_l
 \sum_{m:\ \lambda_m<1,\ p_m<u_l}
      f_{lm}U_m^\dagger/\sqrt{p_m}\Big\|_{\F}^2
 \le\sum_{lm:\ \lambda_m<1,\ p_m<u_l}|f_{lm}|^2 .
\]
Indeed $\sum_l a_l B_l=S$, and the normalized $U_m^\dagger$ are
orthonormal. Here $w(u_l,p_m)=1$.

For $u_l\le p_m$ and $t\le\alpha\lambda_m s_k$ the residual
numerator is $L_l(t/\lambda_m)U_m^\dagger$. Its diagonal cost is
at most $e^2 n a_l d_{lm}u_l/\lambda_m\le e^2d_{lm}u_l/p_m$.
On the remaining region $t>\alpha\lambda_m s_k$ expand
\[
 A_lU_m^\dagger=A_l(U_m-\widetilde U_m)^\dagger
       +(A_l-C_l)\widetilde U_m^\dagger+C_l\widetilde U_m^\dagger .
\]
In the diagonal bound the integral contributes
$1/\max(s_i,\alpha\lambda_m s_k)$. For the first term use $1/s_i$;
for the second use $1/(\alpha\lambda_m s_k)$. As
$A_l A_l^\dagger\le S$, $\widetilde U_m\widetilde U_m^\dagger=p_m S$,
$d_{lm}\le2qp_m$ and $p_m/\lambda_m=1/n$, their total cost is
$\operatorname{poly}(r)q(R+R_*)/\alpha$. For the third term use
$1/s_i$ and $C_l C_l^\dagger=u_l S$, giving
$n a_l u_l d_{lm}\le (u_l/p_m)d_{lm}$.

Summing over $f$ replaces $|f_{lm}|^2$ by $d_{lm}$. Finally
$\sum_{lm} w(u_l,p_m)d_{lm}\lesssim\sum_{jm}w_{jm}Q_{jm,jm}$:
each row has at most two nonzero entries, $u_l\le2p_j$ there, and
$\sum_l a_l|o_{lj}|^2=1$. By \eqref{seed} all remaining errors
are at most $\operatorname{poly}(r)e^{-L/2}R_*$, hence at most
$R_*/4$ for $L\ge C\ln(2r)$ with $C$ large enough. The remaining
$R_*/4$ in \eqref{unused} dominates $c\mathcal V/r$. This proves
\cref{measure}.\hfill$\square$

\section{An ensemble for the complementary channel}\label[appendix]{sec:rvcost}
We construct a single ensemble to lower bound $\chi_{\N^c}(\pi)$
and control the diagonal cost in \eqref{meas}. Write
$h_G^{(U)}(Z)=\langle Z,(L_G+U R_G)^{-1}Z\rangle$, so
$h_G=h_G^{(1)}$. The polar factors below act on the environment.

Let $V_j$ be Hilbert--Schmidt orthonormal matrices, $1\le j\le r$,
$g_j=V_jV_j^\dagger$, $g=\sum p_jg_j>0$, $p_j>0$, $\sum p_j=1$,
and $V_j=\sqrt{g_j}W_j$ with $W_j W_j^\dagger=I$ after padding.
Let $K\ge 2$. Put
\[
 A'_j=(\sqrt{g_j}-\sqrt g)W_j,\qquad h_j=\|A'_j\|_{\F}^2,
 \qquad D=\sum_j p_j h_j .
\]
For $p_j\le1/(rK)$ and $l\in\mathbb Z$ set
\[
 \lambda_l=2^l,\qquad Q_{jl}={\bf1}_{[\lambda_l,2\lambda_l)}
       (A_j'^\dagger A_j'),\qquad
 E_{jl}={\bf1}_{\{g<\lambda_l/K\}}A'_j Q_{jl}.
\]
For $p_j>1/(rK)$ put $E_{jl}=0$. We sum only over nonempty
singular bands and call the indices $p_j\le1/(rK)$ cut indices. Write
\[
 E_j=\sum_l E_{jl},\quad Y_j=V_j-E_j,\quad
 A=\sum_jp_j\|E_j\|_{\F}^2,
\]
\[
 C=\sum_jp_j(Y_jY_j^\dagger+E_j E_j^\dagger),\qquad
 \mathcal P=\sum_{j,l}p_j\Tr E_{jl}^\dagger\ln(\lambda_l g^{-1})E_{jl}.
\]
Then $A\le D$, $\|Y_j-\sqrt g W_j\|_{\F}^2\le h_j$ by orthogonal
right domains, and
\begin{equation}\label{eq:rvcord}
 g\le 2C\lesssim g,\qquad
 Y_jY_j^\dagger\le k g,\qquad k=c_0 r K
\end{equation}
for a numerical $c_0$ (verified below).

Let $\chi_{\N^c}(\pi)$ refer to the channel
$\N^c(|j\rangle\langle m|)=V_jV_m^\dagger$ at $\pi=\operatorname{diag}(p_j)$.
Define
\begin{align*}
 \beta_{jm}&=p_jp_m+\min(p_j,p_m)/r,\quad
 w_{jm}=\min(1,\max(rp_j,p_j/p_m)),\\
 F_{jm}&=V_jY_m^\dagger-\delta_{jm}\sum_l p_l V_l Y_l^\dagger,\qquad
 \mathcal J=\sum_{j\ne m}\beta_{jm}\mathcal K_{g_j+g_m}(V_j V_m^\dagger).
\end{align*}
The form $\mathcal K$ is taken on the indicated support.
For $0<\delta<1/64$ set $M=\delta^{-1/2}$. In mixed eigenbases
$g\ket b=g_b\ket b$ and $g_j\ket\lambda=\lambda\ket\lambda$, with
eigenvalues repeated according to multiplicity, put
\[
 H_j=\ln(M/8)\sum_{b,\lambda:\ \lambda\ge M g_b}
        \lambda|\langle b|\lambda\rangle|^2,\qquad
 \mathcal D=D+\mathcal J+\sum_jp_j H_j .
\]
We reserve this spectral tail $H_j$ to control $F_{jj}$.

\begin{boxlemma}[Estimates for the retained factors]\label{lem:ensemble}
For sufficiently small $\delta$ and $K\ge1/\delta$,
\begin{align}
 (\ln 2)\chi_{\N^c}(\pi)&\ge\mathcal P-\ln(1/\delta)A+c\mathcal D,\label{eq:rvclow}\\
 \sum_{jm}p_m w_{jm}h_C(F_{jm})&\le
 \operatorname{poly}(r,K)\mathcal D .\label{eq:rvcmed}
\end{align}
Here $c>0$ is numerical. For each $\epsilon>0$, first choose $\delta$
sufficiently small, then $K\ge1/\delta$, and let $U=e^{100L}$ for
$L\ge C_{\epsilon,K}r$. Then
\begin{equation}\label{eq:rvchigh}
 \sum_{jm}p_m w_{jm} h_C^{(U)}(F_{jm})
 \le\epsilon\mathcal D+C_*' A
\end{equation}
with $C_*'$ independent of $\epsilon,K,r,L,\delta$.
\end{boxlemma}

\begin{proof}
\emph{Order bounds.}
We first verify \eqref{eq:rvcord}. On cut indices
$\|g^{-1/2}(A_j'-E_j)\|_{\op}\lesssim\sqrt K$:
split $g$ into dyadic bands $[2^n,2^{n+1})$, and group the blocks by
$l-n$. At fixed offset they have orthogonal domains and ranges,
operator norm at most $2^{(l-n+1)/2}$, and $2^{l-n}\le2K$.
On the other indices $g_j\le rKg$ directly. Consequently
$\sum_j p_jY_j Y_j^\dagger\lesssim g$ by summing the sharper
$O(K)g$ bound on the cut indices only, which proves \eqref{eq:rvcord}
since $E_jE_j^\dagger\le 2g_j+2Y_jY_j^\dagger$ and
$g_j\le 2(Y_jY_j^\dagger+E_jE_j^\dagger)$.

\paragraph{Lower bound.}
Consider a singleton or an equal-probability pair with probabilities
$q_j$ on its support. Put $\sigma=\sum q_jg_j$ and let
$Z=[\sqrt{q_j}V_j]_j$ be a block row, so $\sigma=ZZ^\dagger$.
We use the scalar inequality, for $x\ge0$, $y>0$,
\[
 x\ln(x/y)-x+y\ge\tfrac14(\sqrt x-\sqrt y)^2+
 x\ln_+\!\frac{x}{My}+\ln(M/8)x\,\mathbf1_{\{x\ge My\}}.
\]
Indeed the last two terms vanish for $x<My$, where the left side
dominates $(\sqrt x-\sqrt y)^2$ by $\ln t\le t-1$.
For $x\ge My$ they sum to $x\ln(x/(8y))$, leaving at least $x/4$.
In mixed eigenbases of $\sigma,g$ we thus obtain
\begin{align*}
 (\ln2)D(\sigma\Vert g)
 &\ge \tfrac14\|\sqrt\sigma-\sqrt g\|_{\F}^2
 +\int_0^\infty\|\mathbf1_{\{g<v\}}Z
             \mathbf1_{\{Z^\dagger Z>Mv\}}\|_{\F}^2\,\frac{dv}{v},
\end{align*}
with an additional $H_j$ for a singleton $j$.
The integral follows by integrating each eigenvalue pair over
$y<v<x/M$.

In the integral project further on the right onto the orthogonal
$Q_{jl}$ in their respective input summands, retaining only cut
indices and $v\le\delta\lambda_l$. On the left project onto
$P=\mathbf1_{\{g<\min(v,\lambda_l/K)\}}$.
The resulting block differs from $\sqrt{q_j}P A'_j Q_{jl}$
in Frobenius norm by at most
$(1+\sqrt M)\sqrt{v\operatorname{rank}Q_{jl}}$:
the omitted part of $Z$ has operator norm at most $\sqrt{Mv}$,
and $\|P\sqrt g\|_{\op}\le\sqrt v$. The cross term in the
squared norm costs $O(\sqrt{Mv\lambda_l}\operatorname{rank}Q_{jl})$.
After integration the total loss is $O(\delta^{1/4})\sum_jq_jh_j$,
since $\sqrt{M\delta}=\delta^{1/4}$, $q_j\ge1/2$ on the support
and $\sum_l\lambda_l\operatorname{rank}Q_{jl}\le h_j$.
As $1/K\le\delta$, the retained squared terms integrate to
\[
 \sum_{jl}q_j\Tr E_{jl}^\dagger
               \ln(\delta\lambda_l g^{-1}) E_{jl}.
\]

For each unordered pair $j,m$, replace mass $\beta_{jm}/4$ at
each endpoint of the spectral ensemble of $\pi$ by the four
equal-amplitude superpositions with fourth-root phases, equally
weighted. Since $\sum_m\beta_{jm}\le2p_j$, at least $p_j/2$ remains
at each singleton. The four outputs have average $(g_j+g_m)/2$
and are bounded by $g_j+g_m$. Thus along the segments from this
average the Hessian of $\rho\mapsto\Tr\rho\ln\rho$ dominates
$\K_{g_j+g_m}$, by order reversal on the support.
Averaging that form on the deviations
$(zV_jV_m^\dagger+\bar zV_mV_j^\dagger)/2$ gives
$\K_{g_j+g_m}(V_jV_m^\dagger)/2$. Taylor's integral weight
contributes another factor $1/2$; singular endpoints follow by
continuity. The total gain is at least $\mathcal J/16$.
The singleton terms retain $D/8+\sum_j p_j H_j/2$ before the
$O(\delta^{1/4})D$ loss, proving \eqref{eq:rvclow}.

\paragraph{Diagonal terms.}
Put $\Delta_j=\sqrt{g_j}-\sqrt g$ and $B=M^2$. We claim
\[
 \sum_{g_a\ge B g_b}|(\Delta_j)_{ba}|^2
 \lesssim H_j/\ln(M/8)+h_j/M .
\]
Group $g_b$ in $[\gamma,2\gamma)$ dyadically. Enlarge the columns
to $g_a\ge B\gamma$ and split $\sqrt{g_j}$ at $\lambda=2M\gamma$.
The diagonal matrix $\sqrt g$ has no entries on this block.
Dropping the column projection on the high part gives the first
term by the definition of $H_j$. Dropping the row projection on the
low part gives at most
\[
 \sum_{\gamma}\sum_{\lambda\le 2M\gamma,\ g_a\ge B\gamma}
 2M\gamma|\langle\lambda|a\rangle|^2
 \le \frac{16M}{B}h_j,
\]
by summing the geometric series and using
$g_a\le4(\sqrt{g_a}-\sqrt\lambda)^2$ on this range.

Since $V_jY_j^\dagger-g=\sqrt g\,\Delta_j
 -\sqrt g W_jE_j^\dagger+A'_jY_j^\dagger$,
the last two terms cost at most $\|E_j\|_{\F}^2$ and $kh_j/U$
in $h_g^{(U)}$, respectively. The first costs
$\sum_{ab}g_a|(\Delta_j)_{ab}|^2/(g_a+U g_b)$, at most $h_j$
for $U=1$. For large $U$, split at $g_a=B g_b$. Hermiticity and
the claim bound the high part, and the rest costs at most $Bh_j/U$.
Centering at the weighted mean minimizes the sum with weights
$p_j=p_j w_{jj}$, and $h_C^{(U)}\le2h_g^{(U)}$.
This proves the diagonal bounds by taking $\delta$ small and then
$L$ large.

\paragraph{Off-diagonal terms.}
For $j\ne m$ and $U\ge1$ put
\[
 H_{jm}=g_j+g_m,\qquad J_{jm}=\K_{H_{jm}}(V_j V_m^\dagger),
\]
\[
 Z_{jm}=(L_g+U R_g)^{-1}(Y_jY_m^\dagger),
 \quad t_{jm}=h_g^{(U)}(Y_jY_m^\dagger).
\]
Write $Z=Z_{jm}$, $t=t_{jm}$, $H=H_{jm}$ and $h=h_j+h_m$.
By construction,
\[
 \|\sqrt g Z\|_{\F}^2+U\|Z\sqrt g\|_{\F}^2=t,\qquad
 \|Z\|_{\op}\le \rho:=k/(2\sqrt U).
\]
For the last bound write $Y_jY_m^\dagger=\sqrt g\,T\sqrt g$ with
$\|T\|_{\op}\le k$ and integrate $e^{-vg}Y_jY_m^\dagger e^{-vUg}$
over $v\ge0$. Cauchy--Schwarz on two unit vectors gives the claim
since $\int_0^\infty ge^{-2vg}dv=I/2$.

For any test matrix $D'$ the quadratic form dual to $\K_H$,
evaluated on its compression to $\operatorname{supp}H$, is at most
\[
 \int_0^1 a^s b^{1-s}\,ds,\qquad
 a=\|\sqrt H D'\|_{\F}^2,\quad b=\|D'\sqrt H\|_{\F}^2 .
\]
This follows from $1/f(x,y)=\int_0^1 x^s y^{1-s}ds$ and H\"older
in the eigenbasis of $H$. For $D'=Z$, writing
$\sqrt{g_j}=\sqrt g+\Delta_j$ and similarly for $m$ yields
$a\lesssim t+\rho^2 h$ and $b\lesssim t/U+\rho^2 h$.
Thus for $R_0=t+k^2h/\sqrt U$ we have $a\lesssim R_0$ and
$b\lesssim R_0/\sqrt U$. Integration gives
\[
 |\langle Z,V_jV_m^\dagger\rangle|
 \lesssim\sqrt{R_0 J_{jm}/(1+\ln U)}.
\]
The coefficient of $t$ in $R_0$ is independent of $k$.

It remains to account for the difference
$V_jV_m^\dagger-Y_jY_m^\dagger=E_jY_m^\dagger+V_jE_m^\dagger$.
The first term satisfies $h_g^{(U)}(E_jY_m^\dagger)\le kh_j/U$
by the right inverse weight. For the second term, estimating each
pair separately would lose a factor of $r$ on $A$. We instead
combine the terms for each $m$. Set
\[
 T_0=\sum_{j\ne m}p_m w_{jm}t_{jm},\qquad
 D_m'=\sum_{j\ne m}w_{jm}Z_{jm}^\dagger V_j .
\]
For fixed $m$ abbreviate $w_j=w_{jm}$, $Z_j=Z_{jm}$ and
$d_j=t_{jm}+\rho^2 h_j$, excluding $j=m$ throughout.
In $\|D_m'\|_{\F}^2$ the diagonal terms sum to at most
$2\sum_j w_jd_j$. For $j\ne l$, use the preceding dual bound
with $H_{jl}$, test matrix $Z_jZ_l^\dagger$, and the arithmetic
mean $(a+b)/2$ in place of the integral. This gives
\[
 |\Tr Z_j^\dagger V_jV_l^\dagger Z_l|
 \lesssim \rho\sqrt{J_{jl}(d_j+d_l)},
\]
since $\|\sqrt{H_{jl}}Z_jZ_l^\dagger\|_{\F}^2
\le \rho^2\|\sqrt{H_{jl}}Z_j\|_{\F}^2
\lesssim \rho^2(d_j+d_l)$ and likewise on the right.
As $\sum_jw_j\le r$, Young's inequality yields
\[
 \|D_m'\|_{\F}^2\lesssim
 \sum_j w_jd_j+r\rho^2\sum_{j\ne l}w_jw_l J_{jl}.
\]
The weights satisfy
\[
 p_m w_{jm}\le r\beta_{jm},\qquad
 \sum_m p_m w_{jm}\le2r p_j,\qquad
 \sum_m p_m w_{jm}w_{lm}\le2r\min(p_j,p_l)\le2r^2\beta_{jl}.
\]
Consequently $\sum_m p_m\|D_m'\|_{\F}^2
\lesssim T_0+r^3\rho^2(D+\mathcal J)$.

Now expand $t_{jm}=\langle Z_{jm},Y_jY_m^\dagger\rangle$
and sum. The $V_jE_m^\dagger$ terms together are bounded by
$\sqrt{A\sum_m p_m\|D_m'\|_{\F}^2}$. Cauchy--Schwarz on the
other two terms gives
\begin{align*}
 T_0\lesssim{}&
 \sqrt{(T_0+rk^2D/\sqrt U)\,r\mathcal J/(1+\ln U)}
 +\sqrt{T_0\,rkD/U}\\
 &+\sqrt{A\big(T_0+r^3\rho^2(D+\mathcal J)\big)} .
\end{align*}
Absorb the terms containing $\sqrt{T_0}$ by Young's inequality.
Since $F_{jm}=Y_jY_m^\dagger+E_jY_m^\dagger$ for $j\ne m$ and
$h_C^{(U)}\le2h_g^{(U)}$, we obtain
\[
 \sum_{j\ne m}p_m w_{jm}h_C^{(U)}(F_{jm})
 \lesssim T_0+rkD/U
 \lesssim \frac{r\mathcal J}{1+\ln U}+A+
           \frac{r^3k^2}{\sqrt U}(D+\mathcal J).
\]
At $U=1$ this proves \eqref{eq:rvcmed}. At $U=e^{100L}$ the
first and last terms have arbitrarily small coefficients relative
to $\mathcal D$ for $L\ge C_{\epsilon,K}r$, while the coefficient
of $A$ is absolute. This proves \eqref{eq:rvchigh}.
\end{proof}

\section{A uniformly bounded reference amplitude}\label[appendix]{sec:setup}
We now use the two sides of \eqref{goal} simultaneously. The
notation in the measurement lemma refers to the reference side
$R$, while $V_j,Y_j,E_j$ refer to the environment. In particular
the polar factors in the two preceding sections are unrelated.
Let $\pi=\xi_A$ have rank $r$, and write all input indices in its
eigenbasis on its support; $r=1$ is trivial. Let
\[
 \N^c(|j\rangle\langle m|)=V_jV_m^\dagger,\qquad
 \langle j|\xi|m\rangle=U_jU_m^\dagger,\qquad
 X=\sum_j V_j\otimes U_j,\qquad P=XX^\dagger.
\]
These factorizations exist by positivity of the two block matrices.
We have $P=(\N^c\otimes\id)\xi$, $g=\N^c(\pi)$, $S=\xi_R$,
$\Tr U_jU_m^\dagger=p_j\delta_{jm}$.
Take $L$ sufficiently large compared with $r$ and assume
$\Delta(\N^c)\le e^{-1000L}$. In Lemma~\ref{measure} use parameter
$10L/3$; let $H_{\rm sep}$ be its $H$, and set
$\mathcal V=B+R_*+R+T$ in that lemma's notation. By adjunction $H_{\rm sep}$ also equals the
sum over $s_i\ge e^{10L}s_k$ with weight $1/s_i$.
Thus
\begin{equation}\label{resources}
 \mathcal L_\xi(Q)+(c/r)\mathcal V+c L H_{\rm sep}
 \le (\ln 2)J+C_1\sum_{jm}w_{jm}Q_{jm,jm}
 \quad(Q\ge0,\ Q_{jm,jm}\le e^{-20L}p_m),
\end{equation}
where $\mathcal L_\xi$ is the logarithmic sum in \cref{measure}. This uses the fixed
fraction of $R_*$ left in \eqref{unused} and \eqref{seed}.
In the rest of the proof $K$ and $0<\eta<1$ are numerical parameters
with $K\eta>1$. A quantity denoted by $\mathrm{err}$ is bounded
in absolute value by $C_{K,\eta}(2r)^b(1+L)^b e^{-cL}$
with some absolute $b,c>0$, not necessarily identical at each occurrence.
For example $\mathrm{err}\,\mathcal V$ can be made arbitrarily small
relative to $r^{-b_0}\mathcal V$ for any fixed $b_0$ by taking
$L\ge C_{K,\eta,b_0} r$.

\paragraph{Two polar decompositions.}
Put $\Delta=\Delta(\N^c)\le e^{-1000L}$. We have
$\|V_jV_m^\dagger-\delta_{jm}g\|_1\le\Delta$:
for $j\ne m$ use the two differences of outputs for the equal
superpositions with phases $\pm1$ and $\pm\mathrm i$, each with
coefficient of modulus $1/2$.
The square-root trace inequality
$\|\sqrt D-\sqrt F\|_{\F}^2\le\|D-F\|_1$ for positive matrices
gives $h_j\le\Delta$. To see the inequality put
$A=\sqrt D$, $B'=\sqrt F$ and test $D-F$ against
$\operatorname{sgn}(A-B')$. The trace is
$\Tr|A-B'|(A+B')\ge\Tr(A-B')^2$ by taking the diagonal in the
eigenbasis of $A-B'$. Applying the inequality also to the row Gram
matrix of the vertical stack of all $V_j$ against $I_r\otimes g$
gives, by polar decomposition, coisometries $O_j$ with
$O_jO_m^\dagger=\delta_{jm}I$ and
\[
 \sum_j\|V_j-\sqrt g O_j\|_{\F}^2\le r^2\Delta.
\]
On the reference side let $\mathcal I=\{j:p_j>1/(r^2 K)\}$.
Take the polar coisometry for the vertical stack of $U_j$ on
$\mathcal I$, and individual polar coisometries elsewhere.
Write $\widetilde U_j=\sqrt{p_j S}Z_j$, $Z_jZ_j^\dagger=I$
for these new choices and $B_j=U_j-\widetilde U_j$.
This redefinition is used only after the measurement lemma.
We have $Z_j Z_m^\dagger=\delta_{jm}I$ on $\mathcal I$,
$B_jB_j^\dagger\le4S$, and
\begin{equation}\label{refpolar}
 \sum_j\|B_j\|_{\F}^2\le 4r^2K B+8R .
\end{equation}
Indeed apply the second bound in \eqref{eq:root} with base
$\bigoplus_{\mathcal I}p_j S$ and block discrepancy
$(D_{jm})_{\mathcal I}$. The harmonic form is at most $r^2K B$.
Use the first bound in \eqref{eq:root} on the remaining indices.

\paragraph{Normalization.}
Let $a_j=Y_j-\sqrt g O_j$ on \emph{all} input indices. In particular
$\sum_j\|a_j\|_{\F}^2\lesssim r^2\Delta$,
$a_j a_j^\dagger\lesssim r K g$, with the sharper bound
$O(K)g$ on cut indices. Set
\begin{align}
 Y^r&=\sum_jY_j\otimes U_j,\qquad
 Y=Y^r-\sum_j a_j\otimes B_j
  =\sum_j\big(Y_j\otimes\widetilde U_j+\sqrt g O_j\otimes B_j\big),
 \nonumber\\
 E&=X-Y=\sum_j(E_j\otimes U_j+a_j\otimes B_j),\qquad
 W=YY^\dagger,\qquad \Gamma=C\otimes S,\quad G=g\otimes S .
 \label{normalized}
\end{align}
Then, with an \emph{absolute} $m$,
\begin{equation}\label{normbounds}
 W\le m\Gamma,\quad
 \|E\|_{\F}^2\le 2A+\mathrm{err}\,\mathcal V,\qquad
 \Tr_R EE^\dagger\le (4+2m)C .
\end{equation}
For the first bound the terms $Y_j\otimes\widetilde U_j$ on
$\mathcal I$ have mutually orthogonal right supports and their
sum has row Gram matrix at most $\Gamma$. On the other indices
$Y_jY_j^\dagger\le c_0 K g$ with $c_0$ absolute. Finally
$\sum_j B_jB_j^\dagger\le2\sum_j(U_jU_j^\dagger+p_jS)=4S$.
Using $g\le 2C$ and orthogonality of the $O_j$ gives
\[
 \|\Gamma^{-1/2}Y\|_{\op}\le
 1+\sqrt{2c_0}\sum_{j\notin\mathcal I}\sqrt{Kp_j}+\sqrt8
 \le 1+\sqrt{2c_0}+\sqrt8 .
\]
In particular $m$ is independent of $K$. The norm bound on $E$
follows from trace orthogonality of $U_j$ and \eqref{refpolar}.
For the last assertion use
$EE^\dagger\le2P+2W$. We also have
$\sum_jY_jY_j^\dagger\lesssim r K g$:
use $\sum p_j g_j=g$ and $p_j>1/(rK)$ on uncut indices,
and $Y_jY_j^\dagger\lesssim Kg$ on the others.

\section{Restoring the removed amplitudes}\label[appendix]{sec:restore}
The expansion in \cref{lem:rect} leaves one logarithmic quadratic
form in $E=X-Y$. The main point is to keep the coefficient of each
large logarithm equal to one, without assuming any lower bound on
the eigenvalues of $g$ or $S$.

Write $F=Y^\dagger Y$, $\Delta=\Delta(\N^c)$,
$\mathcal D_0=\{j:p_j\le 1/(r^2K)\}$ and
$\mathcal I_{\rm cut}=\{j:p_j\le1/(rK)\}$.
In this appendix $C_0$ denotes the comparison matrix $C$ of
\cref{sec:rvcost}, to distinguish it from numerical constants.
By \eqref{eq:rvcord}, $g/2\le C_0\le C_*g$ for an absolute $C_*\ge1$.
Write $c_a$ for its eigenvalues. Center matrices on the reference by
$Z^\circ=Z-(\Tr_R Z)\otimes S$. This is an orthogonal projection for
squared-entry sums with reference weights $1/s_i$, $1/s_k$ or
$1/(s_i+s_k)$: only the diagonal $i=k$ changes, and on that
diagonal the three weights are proportional.
We may bound the error in \eqref{normbounds} by $e^{-990L}\mathcal V$
by the estimates in \cref{sec:setup}.

\subsection{The restoration estimate}
Set $h_0=h_\Gamma(W-\Gamma)$, $\nu=\Tr_R EY^\dagger$ and
$V=(EY^\dagger)^\circ$. We prove
\begin{align}
 &\left\langle E,\left[\ln(L_P+R_F)-L_{\ln G}\right]E\right\rangle
 \le {\cal P}+(\ln\eta)A
 +\sum_{abik}\frac{|V_{ab,ik}|^2}{c_b s_k}
  \ln\!\left(1+\frac{2C_*c_b s_k}{(c_a+c_b)s_i}\right)\notag\\
 &\qquad+\sum_{ab}\frac{|\nu_{ab}|^2}{c_b}
                \ln(1+C_*c_b/c_a)
 +C(K\eta)^{-1/4}(A+h_0)
 +C\sqrt{A\,r H_{\rm sep}/\eta}+e^{-L/8}(A+\mathcal V+h_0).
 \label{qr:rest}
\end{align}
Both environment indices on the right are in the $C_0$ basis.
The constants displayed as $C$ are absolute. We may increase the
absolute lower bound on $L/(\ln(2r)+\ln K)$ throughout the proof;
in particular $1/\eta<K$.

\paragraph{The logarithm of a threshold.}
For $v>0$ let $f_v(t)=t/(t+v)$ and
$\mathcal F_v=f_v(L_P+R_F)$. There is no component of $E$ in the
joint kernel, since $\mathbf1_{\ker P}(X-Y)\mathbf1_{\ker F}=0$.
Hence the logarithmic difference in \eqref{qr:rest} is the integral
of $\mathcal F_v-f_v(L_G)$ against $dv/v$ on the quadratic form in $E$.

Work in eigenbases of $g$ and $S$. In the expansion \eqref{normalized}
assign threshold $\eta\lambda_\ell s_i$ to row $(a,i)$ of
$E_{j\ell}\otimes U_j$ and $g_a s_i$ to that row of $a_j\otimes B_j$.
Let $D(v)$ collect the terms in each row whose thresholds are at most
$v$, and put $H(v)=E-D(v)$. Then
\[
 \int_0^\infty\big(\|H(v)\|_{\F}^2-\langle E,f_v(L_G)E\rangle\big)
         \frac{dv}{v}=\mathcal P+A\ln\eta .
\]
Indeed $\int_0^\infty(\mathbf1_{v<t}-f_v(s))\,dv/v=\ln(t/s)$.
For a pair of terms take $t$ to be the smaller threshold and $s=g_a s_i$.
A pair involving a correction has zero logarithm: on a nonzero row
of $E_{j\ell}$ we have $g_a<\lambda_\ell/K<\eta\lambda_\ell$.
For the other pairs the logarithm is independent of $i$.
Trace orthogonality of $U_j$ removes distinct input indices, and
the right supports $Q_{j\ell}$ are orthogonal at fixed $j$.

Since $\mathcal F_v\le I$, it remains to bound
\[
 \int_0^\infty
 \left[2\operatorname{Re}\langle D(v),\mathcal F_v E\rangle
           -\langle D(v),\mathcal F_v D(v)\rangle\right]\,\frac{dv}{v}.
\]
We split $\mathcal F_v=N_v+f_v(R_F)$, where $N_v\ge0$.
We may drop the negative square for $N_v$; for $f_v(R_F)$
we retain it to obtain the sharp logarithms.

\paragraph{Three families of spectral bands.}
Split $D(v)$ according to
$E_{j\ell}\otimes\widetilde U_j$, $E_{j\ell}\otimes B_j$ and
$a_j\otimes B_j$, retaining the thresholds above.
Write each family as $J(v)=\sum_u J_u(v)$.
For the first two take, respectively, $T_j=\widetilde U_j$ or $B_j$ and set
\[
 J_u(v)=\sum_{j,\ell+n=u}E_{j\ell}\otimes
 S_n\mathbf1_{\eta\lambda_\ell S\le v}T_j,\qquad
 S_n=\mathbf1_{[2^n,2^{n+1})}(S).
\]
For the third take $J_u(v)=\mathbf1_{[2^u,2^{u+1})}(G)
\mathbf1_{G\le v}\sum_j a_j\otimes B_j$.
In all cases $J_u(v)=0$ for $v<\eta2^u$. Put
$d_u=\sup_v\|J_u(v)\|_{\F}$ and $M=\sum_u d_u^2$.
We will use only
\begin{equation}\label{qr:bands}
 \|J_u(v)\|_{\op}^2\le b\,2^u,\qquad
 J_u(v)=\mathbf1_{G\le b2^u}J_u(v),\qquad
 \begin{cases}
 b=C/K,\ M\le 2A+e^{-990L}\mathcal V &\text{(first)},\\
 b=Cr^3K,\ M\le e^{-990L}\mathcal V &\text{(other two)}.
 \end{cases}
\end{equation}
To check the operator bounds, at fixed $j$ the summands in $\ell$
have orthogonal left and right supports by $S_n$ and $Q_{j\ell}$.
In the first family their squared norms are at most $4p_j2^u$.
On $\mathcal I_{\rm cut}\setminus\mathcal D_0$ the right supports
are also orthogonal across $j$ by the joint polar decomposition.
Use $\sum_{j\in\mathcal I_{\rm cut}}p_j\le1/K$ on these terms and
$\sum_{j\in\mathcal D_0}\sqrt{p_j}\le1/\sqrt K$ on the rest.
In the second family use $B_jB_j^\dagger\le4S$ and sum the norms
over $j$. In the third, each row Gram matrix before the spectral
projection is bounded by $CrK G$, since $a_j a_j^\dagger\lesssim rKg$.
The support assertions follow from the cut $g<\lambda_\ell/K$
in the first two families and from the definition in the third.

At fixed $u$, thresholding is a common left projection: on each
$S_n$ the value of $\ell=u-n$ is fixed. Thus $d_u$ is the norm with
thresholding removed. For the first family with $U_j$ in place of
$\widetilde U_j$, summing the squared norms over $u$ gives $A$:
sum over $n$ at fixed $\ell$ and then use
$\Tr U_j U_m^\dagger=p_j\delta_{jm}$.
The second family is precisely the error of this substitution.
For the last two families the sum of squared norms is bounded by
\[
 r\sum_j(\|E_j\|_{\F}^2+\|a_j\|_{\F}^2)\|B_j\|_{\F}^2,
\]
which is at most a polynomial in $r,K$ times $\Delta\mathcal V$
by \eqref{refpolar} and the polar decompositions. This proves
\eqref{qr:bands}.

\subsection{A common estimate for the three families}
Put $T(v)=J(v)/\sqrt v$, $\beta=b/\eta$ and $q=4/3$.
Here and in the next subsection $\|Z\|_{L^p}^p=\int_0^\infty\|Z(v)\|_p^p\,dv$
uses the Schatten $p$-norm. Summing the operator bounds gives
$\|T(v)\|_{\op}\lesssim\sqrt \beta$. We also have
\begin{equation}\label{qr:bandsLp}
 \|T\|_{L^p}^p\lesssim \beta^{p/2-1}M\quad(p=2q,4),\qquad
 \|(G/v)^{1/4}T\|_{L^2}^2\lesssim\sqrt \beta\,M .
\end{equation}
Indeed on $\eta2^n\le v<\eta2^{n+1}$ group by $h=n-u\ge0$.
For fixed $h$ the first integral is bounded by
$C \beta^{p/2-1}2^{-h(p/2-1)}M$ using
$\|J_u\|_p^p\lesssim (b2^u)^{p/2-1}d_u^2$.
The second is bounded by $C\sqrt \beta\,2^{-h/2}M$ by the left support
in \eqref{qr:bands}.
Take roots and sum over $h$ using Minkowski.

For every fixed matrix $Z$ with the same number of rows as $J$,
\begin{equation}\label{qr:fixed}
 \|T^\dagger Z/\sqrt v\|_{L^q}
 \lesssim \beta^{1/4}M^{1/4}\|Z\|_{\F}.
\end{equation}
Split $Z$ at squared singular value $av$ into $Z_{\le}(v)$ and
$Z_>(v)$. Integrating each singular value separately gives
\[
 \|Z_{\le}/\sqrt v\|_{L^{2q}}^{2q}=3a^{1/3}\|Z\|_{\F}^2,\qquad
 \|Z_>/\sqrt v\|_{L^q}^{q}=3a^{-1/3}\|Z\|_{\F}^2 .
\]
Use H\"older with exponents $2q,2q$ for the first product, the
operator bound for $T$ for the second, and choose
$a=\beta\|Z\|_{\F}^2/M$; the zero cases are trivial.

\subsection{The left multiplier and the signed increment}
For eigenvalues $\lambda,\mu$ of $P,F$, respectively, the multiplier
$N_v$ has symbol $n_v=v\lambda/[(v+\mu)(v+\mu+\lambda)]\le\lambda/(\lambda+v)$.
Hence $\int_0^\infty (v/\lambda)^{1/2} n_v^2\,dv/v\lesssim1$
for $\lambda>0$, and $n_v=0$ for $\lambda=0$.
Entrywise Cauchy--Schwarz gives
\[
 \left\|\int_0^\infty N_v J(v)\,\frac{dv}{v}\right\|_{\F}^2
 \lesssim\int_0^\infty\Tr[T(v)^\dagger\sqrt{P/v}\,T(v)]\,dv
 \lesssim\sqrt \beta\,(M+\sqrt{M}\|E\|_{\F}).
\]
For the second bound, $\sqrt W\lesssim\sqrt G$ by \eqref{normbounds}
and \eqref{eq:rvcord}. Moreover $H=\sqrt P-\sqrt W$ satisfies
$\|H\|_{\F}\le\sqrt2\|E\|_{\F}$. Indeed for the Hermitian dilation
$\mathsf H(X)=\left(\begin{smallmatrix}0&X\\X^\dagger&0\end{smallmatrix}\right)$,
the upper block of $|\mathsf H(X)|$ is $\sqrt P$. In mixed eigenbases
the scalar inequality $||x|-|y||\le|x-y|$ gives
$\||\mathsf H(X)|-|\mathsf H(Y)|\|_{\F}\le
\|\mathsf H(E)\|_{\F}=\sqrt2\|E\|_{\F}$. Thus the $\sqrt W$ term
uses \eqref{qr:bandsLp} and the remaining term is at most
$\|T^\dagger H/\sqrt v\|_{L^q}\|T\|_{L^4}$ by H\"older.
Pairing the integrated multiplier with $E$ proves the left estimate.

To replace $f_v(F)$ by $Y^\dagger(v+\Gamma)^{-1}Y$, put
$T_v'=Y^\dagger[(v+W)^{-1}-(v+\Gamma)^{-1}]Y$.
We have $\|T_v'\|_{\op}\le 1+m$ and
$\int_0^\infty\|T_v'\|_{\F}^2\,dv\le16m h_0$.
Indeed, $W\le m\Gamma$ gives the first inequality. For the second,
factor out $Y^\dagger\Gamma^{-1/2}$, whose operator norm is at most
$\sqrt m$, and use \eqref{eq:resolvent-square} with $G=\Gamma$.
Thus $\|T'\|_{L^4}\lesssim h_0^{1/4}$.
Writing $T_{\rm all}(v)=D(v)/\sqrt v$, the signed error is at most
\[
 \|T'\|_{L^4}\Big(2\|T_{\rm all}^\dagger E/\sqrt v\|_{L^q}
                 +\|T_{\rm all}\|_{L^{2q}}^2\Big).
\]
Apply \eqref{qr:bandsLp} and \eqref{qr:fixed} to each family.
In both estimates the first family contributes a factor
$(K\eta)^{-1/4}$ and the others gain at least $e^{-200L}$.
Using \eqref{normbounds} and Young's inequality, the two errors
together are bounded by
$C(K\eta)^{-1/4}(A+h_0)+e^{-L}(A+\mathcal V+h_0)$.

\subsection{The right multiplier}
After the replacement the signed numerator at each entry is
$2\operatorname{Re}\bar u z-|u|^2$, for
$u=(D(v)Y^\dagger)_{ab,ik}$, $z=(EY^\dagger)_{ab,ik}$, with
weight $dv/[v(v+c_b s_k)]$. Use the $g$ basis on the left
and $C_0$ on the right. Substitute $t=v/s_i$ row by row:
take row $(a,i)$ of $D_t^{\rm row}$ from $D(ts_i)$.
At fixed $t$ its masks depend only on the environment.
Split $D_t^{\rm row}Y^\dagger$ and $EY^\dagger$ into centered
parts and means tensored with $S$. In a mixed term only $i=k$ occurs
and the weight is $dt/[s_i t(t+c_b)]$. The factor $s_i$ in the mean
cancels $1/s_i$, leaving a sum of centered diagonal entries, hence zero.

The masked row vanishes for $v<g_a s_i$. Use
$2\operatorname{Re}\bar u z-|u|^2\le |z|^2$ on the mean and,
for $v\ge c_b s_i$, on the centered part. The corresponding
integrated weights on $|\nu_{ab}|^2$ and $|V_{ab,ik}|^2$ are at most
\[
 \frac{\ln(1+c_b/g_a)}{c_b},\qquad
 \frac{1}{c_b s_k}\ln\!\left(1+\frac{c_b s_k}{\max(g_a,c_b)s_i}\right).
\]
Since $\max(g,c_b I)\ge(g+c_bI)/2\ge(C_0+c_bI)/(2C_*)$
and $t\mapsto\ln(1+s/t)$ is operator decreasing for $s>0$
by the resolvent integral, switching to $C_0$ on both sides gives
the two logarithmic terms of \eqref{qr:rest}.

\paragraph{The remaining cross term.}
For the centered part below $c_b s_i$ discard the negative square.
A term of threshold $T$ in $D(v)$ contributes the coefficient
\[
 \theta(T)=c_b s_k\int_0^{c_b s_i}
 \frac{\mathbf1_{v\ge T}\,dv}{v(v+c_b s_k)}
 =\left[\ln(1+c_b s_k/T)-\ln(1+s_k/s_i)\right]_+
 \le\ln(1+z),\quad z=\frac{c_b\min(s_i,s_k)}{T},
\]
after removing $1/(c_b s_k)$. This applies after centering because
$T/s_i$ is independent of the reference row.
Cauchy--Schwarz with weight $1/(c_b s_k)$ bounds the first factor by
\[
 \left(\sum_{abik}|V_{ab,ik}|^2/(c_b s_k)\right)^{1/2}
 \le\sqrt m\|E\|_{\F}
\]
by $W\le m\Gamma$. To bound the other factor, expand
$Y=\sum_m(Y_m\otimes U_m-a_m\otimes B_m)$.
For $T=\eta\lambda_\ell s_i$, use
\[
 \left|\sum_\ell\theta(T_\ell) t_\ell\right|^2
 \lesssim \sum_\ell w(z_\ell)|t_\ell|^2,\qquad
 w(z)=\min(z,\sqrt z),
\]
since $\sum_\ell\ln^2(1+z_\ell)/w(z_\ell)\lesssim1$ on a dyadic
progression. For $T=g_a s_i$, group $g_a$ in dyadic bands; at each
entry only one band contributes. In both cases
$z\le c_b\min(1,s_k/s_i)/(\eta\lambda_\ell)$.

\paragraph{The main contribution.}
At fixed $j,i,k$ put $t_m=(D_{jm})_{ik}$ and
$D^\dagger=\sum_m t_m Y_m^\dagger$. We have
$\|D\|_{\F}\le2\|t\|_2$ since the $V_m$ are orthonormal and
$\sum_m\|E_m\|_{\F}^2\le r\Delta$. Also
$\|C_0^{-1/2}D\|_{\op}^2\lesssim rK\|t\|_2^2$
by $\sum_m Y_mY_m^\dagger\lesssim rKC_0$.
Consequently
\begin{align*}
 \sum_{\ell ab}\frac{|(E_{j\ell}D^\dagger)_{ab}|^2}{c_b}
 &\lesssim rK\Delta\|t\|_2^2,&
 \sum_\ell\frac{\|E_{j\ell}D^\dagger\|_{\F}^2}{\lambda_\ell}
 &\le 2\|D\|_{\F}^2 .
\end{align*}
Here $\sum_\ell\|E_{j\ell}\|_{\F}^2\le\Delta$ and
$\sum_\ell E_{j\ell}^\dagger E_{j\ell}/\lambda_\ell\le2I$
by orthogonality of the right singular domains.
Use $w(z)\le\sqrt z$ and interpolate these bounds by Cauchy--Schwarz,
or use $w(z)\le z$ and the second bound alone, to get
\[
 \sum_{\ell ab}w(z_\ell)\frac{|(E_{j\ell}D^\dagger)_{ab}|^2}{c_b}
 \lesssim\min\!\left\{\sqrt{rK\Delta/\eta},\frac{s_k}{\eta s_i}\right\}
 \|t\|_2^2 .
\]
Only the sum over $j$ incurs a factor of $r$ by Cauchy--Schwarz.
Divide by $s_k$ and sum over $j,i,k$. For $s_i\le e^{10L}s_k$
use $1/s_k\le(1+e^{10L})/(s_i+s_k)$ and $B\le\mathcal V$.
Otherwise use the second bound and the adjoint form of $H_{\rm sep}$.
This gives a squared cost at most
$e^{-400L}\mathcal V+CrH_{\rm sep}/\eta$.

\paragraph{The corrections.}
Polynomial losses in $r,K$ are now harmless.
For $E_{j\ell}a_m^\dagger$ use $w(z)\le c_b s_k/(\eta\lambda_\ell s_i)$.
The second environmental bound above with $D=a_m$ gives
$2\|a_m\|_{\F}^2\lesssim r^2\Delta$. The reference factor obeys
$\sum_{ik}|(U_j B_m^\dagger)^\circ_{ik}|^2/s_i\le\|B_m\|_{\F}^2$.
For the remaining terms put
$Z_\ell=\mathbf1_{[\lambda_\ell,2\lambda_\ell)}(g)a_j$
and $D=Y_m$ or $a_m$. Then
\[
 \sum_{\ell ab}\frac{|(Z_\ell D^\dagger)_{ab}|^2}{c_b}
 \lesssim r^3K\Delta,\qquad
 \sum_\ell\frac{\|Z_\ell D^\dagger\|_{\F}^2}{\lambda_\ell}
 \lesssim rK .
\]
Indeed $DD^\dagger\lesssim rK C_0$, $\|D\|_{\F}\le2$ and
$\sum_\ell Z_\ell^\dagger Z_\ell/\lambda_\ell
 \le2a_j^\dagger g^{-1}a_j\lesssim rK I$.
Use $w(z)\le\sqrt{c_b/(\eta\lambda_\ell)}$ and interpolate as before.
For $T_m=U_m$ or $B_m$ we have
$\sum_{ik}|(B_j T_m^\dagger)^\circ_{ik}|^2/s_k\le4\|B_j\|_{\F}^2$.
Thus \eqref{refpolar} bounds the total squared cost of the corrections
by a polynomial in $r,K$ times $\sqrt\Delta\,\mathcal V$,
at most $e^{-400L}\mathcal V$.
Together with the first factor $\sqrt m\|E\|_{\F}$ and
\eqref{normbounds} this gives
$C\sqrt{ArH_{\rm sep}/\eta}+e^{-L}(A+\mathcal V)$,
using $H_{\rm sep}\le2B$.
This completes the proof of \eqref{qr:rest}.

\clearpage
\section{Completing the correlation estimate}\label[appendix]{sec:closing}
We finish the proof of \cref{th:compare}. We return to $C$ for
the comparison matrix. All sums in this section
use eigenbases of $C$ and $S$. To distinguish entries at very different
scales put
\[
 x=s_i/s_k,\quad y=c_a/c_b,\quad z=xy,\quad
 U=e^{100L},\quad \tau=e^{-10L},
\]
\[
 u=(W^\circ)_{ab,ik},\quad v=((EY^\dagger)^\circ)_{ab,ik}.
\]
A summation over entries includes $a,b,i,k$ unless otherwise noted.
The following bounds separate the exponentially small errors from those
that must be at most linear in $r$:
\begin{align}
 \sum_{x\le1}\min(1,z^{-1/2})\frac{|u|^2}{c_b s_k}
 \ &\le C_2 K r H_{\rm sep}+\mathrm{err}\,\mathcal V,\label{ureg}\\
 \sum_{x\le1}\frac{|v|^2}{c_b s_k}
 +\sum_{\substack{x\le1\\y\le U}}\frac{(1+|\ln y|^2)|u|^2}{c_b s_k}
 \ &\le\mathrm{err}\,\mathcal V .\label{vreg}
\end{align}
Here $C_2$ is absolute. To prove these estimates, expand using
\eqref{normalized}. The main term of $u$ is
\[
 \sum_{jm}(Y_jY_m^\dagger-\delta_{jm}C)_{ab}(D_{jm})_{ik}.
\]
The subtraction uses $\sum_j D_{jj}=0$. The other environmental
coefficients are $Y_j a_m^\dagger$, $a_jY_m^\dagger$ and
$a_j a_m^\dagger$; for $v$ the left factor is $E_j$ or $a_j$.
Reference coefficients are $D_{jm}$ or centered products of
$U_j,B_j$ with at least one $B$-factor. The latter have $h_S$
at most $\operatorname{poly}(r,K)\mathcal V$, by \eqref{refpolar}
and the inverse weight on the opposite side.

For each environmental coefficient $Z$ of $u$,
$\|Z\|_1\lesssim\operatorname{poly}(r)e^{-500L}$ and
$\|C^{-1/2} Z C^{-1/2}\|_{\op}\lesssim rK$.
For the main coefficient use polarization, the cut size,
and $\|g-C\|_1\le 2\sqrt{A\Tr C}$.
Thus
\[
 \sum_{ab}\frac{|Z_{ab}|^2}{\sqrt{c_a c_b}}
 =\Tr Z^\dagger C^{-1/2} Z C^{-1/2}
 \le\|Z\|_1\|C^{-1/2} Z C^{-1/2}\|_{\op}.
\]
For $y\le U$ use
$\sqrt y(1+|\ln y|^2)\lesssim (1+L)^2 e^{50L}$.
All terms of $v$, and terms of $u$ with $a_j$ on the left,
satisfy the stronger bound
$\sum |Z_{ab}|^2/c_b\le\operatorname{poly}(r,K)e^{-1000L}$
by the right order bound. This proves \eqref{vreg}.
On $x\le\tau$ a term with $a_m$ on the right has a $B_m$-factor
on the reference side. Indeed $U_j^\dagger S^{-1}U_j\le I$ gives
\[
 \sum_{x\le\tau}|(U_jB_m^\dagger)_{ik}|^2/s_k
 \le \tau\|S^{-1/2}U_j B_m^\dagger\|_{\F}^2
 \le \tau\|B_m\|_{\F}^2 .
\]
Centering changes only the diagonal, excluded here.
On $\tau<x\le1$, $y>U$, $z>e^{90L}$, so the factor $z^{-1/2}$ makes all terms negligible:
$\sum|Z_{ab}|^2/c_b\le\operatorname{poly}(r,K)$ and
$1/s_k\le2/(s_i+s_k)$. On $x\le\tau$ the main term is bounded
without any such factor. Indeed for a scalar array $(t_{jm})$,
\begin{equation}\label{linear}
 \Big\|\sum_{jm} t_{jm}Y_jY_m^\dagger C^{-1/2}\Big\|_{\F}^2
   \lesssim r K\sum_{jm}|t_{jm}|^2.
\end{equation}
The row $(\sum_j t_{jm}Y_j)_m$ has squared norm at most
$4\sum |t_{jm}|^2$ by near orthonormality, and the block column
$(Y_m^\dagger C^{-1/2})_m$ has squared operator norm $O(rK)$
by the last bound of Appendix~\ref{sec:setup}.
Apply this to $t_{jm}=(D_{jm})_{ik}$ and sum with $1/s_k$.
This proves \eqref{ureg}.

In particular, with $h_0$ from \eqref{qr:rest},
\begin{equation}\label{h0}
 h_0\lesssim A+Kr H_{\rm sep}+\mathrm{err}\,\mathcal V .
\end{equation}
Indeed the centered part uses symmetry, with factor $1/(1+z)$.
For the mean, $\Tr_R Y^rY^{r\dagger}-C=-\sum p_j E_jE_j^\dagger$
has harmonic cost at most $A$ since the sum is at most $C$.
Replacing $Y^r$ by $Y$ costs $\mathrm{err}\,\mathcal V$ in
squared harmonic norm. For any two amplitudes $D_1,D_2$,
if $\Tr_R D_2D_2^\dagger\le m'C$, then
$\|(\Tr_R D_1D_2^\dagger)C^{-1/2}\|_{\F}^2\le m'\|D_1\|_{\F}^2$
by concatenating the reference rows. Apply this and its adjoint
to the difference, using \eqref{normbounds}.

\subsection{The mean terms}
Set $\phi(z)=\ln(z)/(z-1)$, $\phi(1)=1$, and
$\psi(z)=\phi(z)+3/(1+z)$. We claim
\begin{align}
 (\ln 2) I(E:R)_P\le\ &\mathcal P+(\ln\eta+C_3)A+C_{K,\eta}rH_{\rm sep}
                   +\mathrm{err}\,\mathcal V\notag\\
 &+\sum\frac{\tfrac12\psi(z)|u|^2+
       2\phi(z)\operatorname{Re}(\bar v u)
       +\ln(1+2C_*/((1+y)x))|v|^2}{c_b s_k}.
 \label{ord}
\end{align}
Here $C_3$ is absolute. Multiply the identity
$D(P\Vert\Gamma)-D(g\Vert C)=I(E:R)_P$ by $\ln 2$. Lemma~\ref{lem:rect}
with upper matrix $P$ (by regularization) bounds $(\ln 2)D(P\Vert\Gamma)$
by $(\ln 2)D(W\Vert\Gamma)$, the linear term
$2\operatorname{Re}\langle E,(\ln W-\ln\Gamma)Y\rangle$
and the left side of \eqref{qr:rest}, up to $O(\|E\|_{\F}^2)$:
the two reference logarithms differ by $O(1)$ in operator norm.
Apply Lemma~\ref{lem:sharp} to $(\ln 2)D(W\Vert\Gamma)$ and
\eqref{eq:gradproject} to linearize the logarithm in the mixed term.
The latter error is $\lesssim\|E\|_{\F}\sqrt{h_0}$.
In \eqref{qr:rest} use $(K\eta)^{-1/4}\le1$ and
$\sqrt{ArH_{\rm sep}/\eta}\le A+rH_{\rm sep}/\eta$. All these costs are
admissible by \eqref{h0}. The quadratic and bilinear forms split
into the mean and centered terms, because their weights at $i=k$
are proportional to $1/s_i$. The centered terms give the sum in
\eqref{ord}.

For the mean let $P_0=\Tr_R W-C$, $B_0=\Tr_R EE^\dagger$ and
$L_0=g-C=P_0+\nu+\nu^\dagger+B_0$. We have
$h_C(L_0)\lesssim A$ by expanding
$L_0=\sum p_j(Y_jE_j^\dagger+E_jY_j^\dagger)$
and applying the one-sided inverse weights and Cauchy--Schwarz
on the concatenated factors. Since $g\le2C$, the lower bound in
\cref{lem:sharp} gives
$(\ln 2)D(g\Vert C)\ge\mathcal K_C(L_0)/2-3h_C(L_0)/2$.
Thus the mean
quadratic terms, apart from allowable harmonic remainders, are
\begin{align*}
 &\tfrac12\mathcal K_C(P_0)
  +\langle\nu+\nu^\dagger,\mathcal T_C(P_0)\rangle
          -\tfrac12\mathcal K_C(L_0)\\
 &\qquad=-\tfrac12\mathcal K_C(\nu+\nu^\dagger)
   -\langle L_0,\mathcal T_C(B_0)\rangle+\tfrac12\mathcal K_C(B_0).
\end{align*}
Here $\mathcal T_C$ is the derivative of $\ln$.
Since $-C\le L_0\le C$, $0\le B_0\le(4+2m)C$, positivity of that
derivative and $\mathcal T_C(C)=I$ bound the last two terms by
$O(\Tr B_0)$. Moreover
\[
 \sum_{ab}\frac{|\nu_{ab}|^2}{c_b}
 \le \sum_{abik}\frac{|(EY^\dagger)_{ab,ik}|^2}{c_b s_k}
 \le m\|E\|_{\F}^2.
\]
In the negative square, the cross term costs at most the first sum
by $f(c_a,c_b)\le1/\sqrt{c_a c_b}$ and Cauchy--Schwarz.
The remaining $-\sum|\nu_{ab}|^2 f(c_a,c_b)$ pays the mean
logarithm in \eqref{qr:rest}, up to an absolute multiple of that
same sum, since $\ln(1+C_*/y)\le\phi(y)+\ln(1+C_*)$.
This proves \eqref{ord}.

\subsection{The two orientations and the sharp logarithm}
Let
\[
 q(y)=\begin{cases}e^{-250L},&y\le U,\\
                    1/y,&y>U,\end{cases}\qquad
 w=\ln(1+q(y)/x).
\]
We show that, up to an error
$C_4 A+C_{K,\eta}r H_{\rm sep}+\mathrm{err}\,\mathcal V$
with $C_4$ absolute, the last sum in \eqref{ord} is at most
\begin{equation}\label{sharpreturn}
 \sum_{x\le1} w\,\frac{|u+v|^2}{c_b s_k}.
\end{equation}
For the $u$ square, pair entries with their adjoints so that we
may use $x\le1$ with coefficient $\psi(z)$, permitting an upper
bound at equality. At $x>1$ the logarithmic coefficient of
$|v|^2$ is bounded. For the mixed term there, use Cauchy--Schwarz
with $\sum |v|^2/(c_b s_k)\le m\|E\|_{\F}^2$.
The other squared factor, after adjunction, has weight
$z\phi(z)^2/(c_b s_k)$ on $x\le1$. This is admissible by
\eqref{ureg} since $z\phi(z)^2\lesssim\min(1,z^{-1/2})$.
Use Young's inequality so that the coefficient on $A$ is absolute.

On $x\le1$ subtract \eqref{sharpreturn}.
The remaining coefficient of $|v|^2$ is bounded above by
$250L+\ln(1+2C_*)$. For $y>U$ both $[\psi(z)-w]_+$ and
$|\phi(z)-w|$ are $O(\min(1,z^{-1/2}))$, by elementary
one-variable estimates at zero and infinity. Use
\eqref{ureg}--\eqref{vreg} and Cauchy--Schwarz. For $y\le U$
the same two coefficients are at most $O(1+L+|\ln y|)$.
Here \eqref{vreg} suffices. This proves \eqref{sharpreturn}
as an upper bound with the asserted errors.

\subsection{Returning to the input measurement}
The numerator in \eqref{sharpreturn} is
$|[(XY^\dagger)^\circ]_{ab,ik}|^2$.
Replace $Y$ by $Y^r$ using
\[
 \ln(1+t)|a+b|^2\le\ln(1+2t)|a|^2+2t|b|^2,\qquad t\ge0.
\]
Indeed $\ln(1+t)\le t/\sqrt{1+t}$ by differentiation, so
$1/\ln(1+t)-1/t$ decreases on $t>0$. Comparing $t$ and $2t$
and using weighted Cauchy--Schwarz proves the claim.
For $t=q(y)/x$ the error is at most $\mathrm{err}\,\mathcal V$.
In detail the correction uses the products $V_j a_m^\dagger$
and $U_j B_m^\dagger$ with their reference means removed.
Use $\sum |(U_j B_m^\dagger)_{ik}|^2/s_i\le\|B_m\|_{\F}^2$.
On the environment side $q(y)/c_b\le2/(c_a+c_b)$, and
$h_C(V_j a_m^\dagger)\le\operatorname{poly}(r,K)e^{-1000L}$
by splitting $V_j=Y_j+E_j$ and using the left inverse weight
for $Y_j a_m^\dagger$ and the right one for $E_j a_m^\dagger$.

Use $F_{jm}$ of Appendix~\ref{sec:rvcost} and define
\[
 R_{ab,jm}=\sqrt{p_m/c_b}(F_{jm})_{ab},\qquad
 Q=R^\dagger\operatorname{diag}_{ab}(2q(c_a/c_b))R .
\]
The matrix $R$ is a contraction. Before centering, it sends
$(z_{jm})$ isometrically to the block row $(\sum_j z_{jm}V_j)_m$
and then multiplies by the block column
$(\sqrt{p_m}Y_m^\dagger C^{-1/2})_m$, which is contractive by the
definition of $C$. Centering precomposes with the orthogonal
projection $I-hh^\dagger$, with $h_{jm}=\delta_{jm}\sqrt{p_j}$.
In fact $R=R_0(I-hh^\dagger)$ for the uncentered map $R_0$, and
$\langle h,z^{ik}\rangle=0$ since $\sum_jD_{jj}=0$. Thus
$(R z^{ik})_{ab}=[(X Y^{r\dagger})^\circ]_{ab,ik}/\sqrt{c_b s_k}$.
Write $\Lambda=\operatorname{diag}_{ab}(2q(c_a/c_b))$.
Compressing $I+t(\Lambda\oplus0)$ by the isometry with block
entries $R,(I-R^\dagger R)^{1/2}$ and using operator concavity gives
\[
 R^\dagger\ln(I+t\Lambda)R\le\ln(I+tQ),\qquad t\ge0 .
\]
Taking $t=s_k/s_i$, the retained sum is at most
$\mathcal L_\xi(Q)$ after extending to all $i,k$.
Crucially no diagonal pinching of this matrix is needed.
Its diagonal entries satisfy
\[
 Q_{jm,jm}=2p_m\sum_{ab}q(y)|(F_{jm})_{ab}|^2/c_b
 \lesssim p_m e^{-100L}rK\le p_m e^{-20L}
\]
because $Y_mY_m^\dagger\lesssim r K C$ and $\|V_j\|_{\F}=1$.
For the centering term use
$\|(\sum_l p_l V_lY_l^\dagger)C^{-1/2}\|_{\F}\le1$ by the
same block-column contraction.
On $y\le U$, $q(y)/c_b\le 2e^{-150L}/(c_a+c_b)$; on $y>U$,
$q(y)/c_b\le 2/(c_a+U c_b)$. Thus
\eqref{eq:rvcmed}--\eqref{eq:rvchigh} give, for any fixed
sufficiently small $\epsilon>0$,
\[
 \sum_{jm} w_{jm} Q_{jm,jm}
 \le (4\epsilon+\mathrm{err})\mathcal D+4 C_*' A
\]
where $C_*'$ is the absolute constant from \eqref{eq:rvchigh}.

\subsection{Choice of constants}
Combining \eqref{resources}, \eqref{eq:rvclow},
\eqref{ord} and \eqref{sharpreturn} yields
\begin{align}
 (\ln 2)\big[I(E:R)_P-J-\chi_{\N^c}(\pi)\big]
 &\le [\ln\eta+\ln(1/\delta)+C_5] A
    +(C_{K,\eta}r-c_1 L)H_{\rm sep} \notag\\
 &\quad +(C_6\epsilon-c_2+\mathrm{err})\mathcal D
    +(\mathrm{err}-c_3/r)\mathcal V .\label{close}
\end{align}
Here $C_5,C_6,c_1,c_2,c_3$ are absolute positive constants.
First fix $\epsilon$ so that $C_6\epsilon<c_2/2$ and then fix
$\delta$ sufficiently small for the estimates in
Appendix~\ref{sec:rvcost}. Next take $\eta$ so small that the
first bracket is negative. Fix $K>\max(1/\delta,1/\eta)$.
Finally take $L=C_7r$, with $C_7$ an absolute constant sufficiently
large for the high-ratio estimates, to absorb the exponentially
small errors, and to make $C_{K,\eta}r-c_1L<0$.
This is possible also for bounded $r$; the case $r=1$ was trivial.
In particular we ensure that the two errors multiplying $\mathcal D$
and $\mathcal V$ have magnitude at most $c_2/4$ and $c_3/(2r)$,
respectively. With $a=1000C_7\ge1$ the diameter hypothesis now yields
\begin{equation}\label{eq:slack}
 \chi_{\N^c}(\pi)+J^{\rightarrow}(A:R)_\xi-I(E:R)_P
 \ge\frac{c_2}{4\ln 2}\mathcal D .
\end{equation}

\Needspace{12\baselineskip}
\subsection{Correlations with a purification}
It remains to express the lower bound in \eqref{eq:slack} in terms
of the state in \cref{th:compare}. Use the Schmidt purification
$\ket{\psi}_{AT}=\sum_j\sqrt{p_j}\ket j_A\ket j_T$ and write
$Z_{jm}=\N^c(\ket j\bra m)=V_j V_m^\dagger$. Then
\begin{align*}
 \tau_{ET}-\tau_E\otimes\tau_T
 &=\sum_j p_j(g_j-g)\otimes\ket j\bra j
   +\sum_{j\ne m}\sqrt{p_jp_m}\,Z_{jm}\otimes\ket j\bra m .
\end{align*}
Recall from \cref{sec:rvcost} that $\mathcal D\ge D+\mathcal J$.
For the diagonal blocks, H\"older's inequality gives
\[
 \|g_j-g\|_1\le 2\|\sqrt{g_j}-\sqrt g\|_{\F}=2\sqrt{h_j},
\]
by writing the difference as
$\sqrt{g_j}(\sqrt{g_j}-\sqrt g)+(\sqrt{g_j}-\sqrt g)\sqrt g$.
Their total trace norm is at most $2\sqrt D$.

For the off-diagonal part $Z_{\rm off}$, we test the full block
matrix against a contraction $U=(U_{jm})$ on $E\otimes T$.
Put $H_{jm}=g_j+g_m$. Both supports of $Z_{jm}$ lie in the
support of $H_{jm}$. In its eigenbasis,
$f(u,v)\ge2/(u+v)$, so the form dual to $\K_{H_{jm}}$ on
the compression of $U_{jm}$ is bounded by
$\Tr H_{jm}(U_{jm}U_{jm}^\dagger+U_{jm}^\dagger U_{jm})/2$.
Using Cauchy--Schwarz over all the blocks and
$\beta_{jm}\ge p_jp_m$, we obtain
\[
 |\Tr U^\dagger Z_{\rm off}|^2
 \le \frac{\mathcal J}{2}\sum_{j\ne m}
     \Tr H_{jm}(U_{jm}U_{jm}^\dagger+U_{jm}^\dagger U_{jm}).
\]
Replacing each $H_{jm}$ by $2g$ on the right costs at most
$2r(r-1)\Delta(\N^c)\mathcal J$, since
$\|g_j-g\|_1\le\Delta(\N^c)$ and $\|U_{jm}\|_{\op}\le1$.
The resulting term is at most $2r\mathcal J$, by
$\sum_m U_{jm}U_{jm}^\dagger\le I$ and
$\sum_j U_{jm}^\dagger U_{jm}\le I$.
Since $2(r-1)\Delta(\N^c)\le1$, duality gives
$\|Z_{\rm off}\|_1^2\le3r\mathcal J$. Hence
\[
 \|\tau_{ET}-\tau_E\otimes\tau_T\|_1^2
 \le (2\sqrt D+\sqrt{3r\mathcal J})^2
 \le (4+3r)\mathcal D\le5r\mathcal D.
\]
Substitution into \eqref{eq:slack} proves \eqref{eq:strict} with
$\kappa=c_2/(20\ln2)$, completing the proof of \cref{th:compare}.
\hfill$\square$

\subsection{Sharpness of the rank dependence}\label{sec:sharp-rank}
The factor $1/r$ in \eqref{eq:strict} is necessary even at arbitrarily
small diameter. For $r\ge2$ consider
\[
 \N^c(X)=(1-t)(\Tr X)I/r+tX^{\mathsf T},\qquad
 0<t\le \min\{1/(r+1),e^{-ar}/2\}.
\]
The unnormalized Choi matrix $(1-t)I/r+tF$, with $F$ the swap,
is positive. This trace-preserving map is therefore a channel and
can serve as a complementary channel. Its diameter is $\Delta(\N^c)=2t$. For $\xi_{AR}=(I/r)\otimes\xi_R$
both $I(E:R)$ and $J^{\rightarrow}(A:R)$ vanish.
Using a maximally entangled purification gives
\[
 \|\tau_{ET}-\tau_E\otimes\tau_T\|_1
 =t\|F/r-I/r^2\|_1=t(r-1/r).
\]
The output for any pure input has eigenvalues
$(1+(r-1)t)/r$ and $(1-t)/r$ (multiplicity $r-1$). Thus at fixed $r$,
\[
 (\ln2)\chi_{\N^c}(I/r)=\tfrac12(r-1)t^2+O_r(t^3)
 \qquad(t\downarrow0).
\]
Consequently, if $\alpha_r$ is any coefficient that can replace
$\kappa/r$ in \eqref{eq:strict} uniformly, then
\[
 \alpha_r\le\lim_{t\downarrow0}
 \frac{\chi_{\N^c}(I/r)}{\|\tau_{ET}-\tau_E\otimes\tau_T\|_1^2}
 =\frac{r-1}{2(\ln2)(r-1/r)^2}\le\frac{1}{2r\ln2}.
\]
\end{document}